\documentclass[reprint,superscriptaddress,aps,pre,floatfix]{revtex4-2}

\usepackage{amsmath,amssymb,amsfonts}
\usepackage{graphicx}
\usepackage{dcolumn}
\usepackage{bm}
\usepackage{color}
\usepackage{comment}
\usepackage[utf8]{inputenc}
\usepackage[english]{babel}
\usepackage{dsfont}
\usepackage{appendix}

\usepackage{placeins}

\usepackage{tikz}
\usetikzlibrary{patterns,decorations,arrows,shapes.geometric,arrows,mindmap,backgrounds,positioning,positioning,fit,backgrounds,positioning,arrows,matrix,calc}
\usetikzlibrary{shapes,backgrounds,mindmap,shadows,shapes.geometric,topaths,arrows,pgfplots.groupplots,fadings,calc,decorations.markings,positioning,chains,fit}
\tikzfading[name=fade l,left color=transparent!100,right color=transparent!0]
\tikzfading[name=fade r,right color=transparent!100,left color=transparent!0]
\tikzfading[name=fade d,bottom color=transparent!100,top color=transparent!0]
\tikzfading[name=fade u,top color=transparent!100,bottom color=transparent!0]
\usepackage{braket}
\usepackage{pgfplotstable}

\pgfplotsset{compat=1.16}

\newdimen\nodeSize
\newdimen\nodeDist
\tikzset{position/.style args={#1:#2 from #3}{at=(#3.#1), anchor=#1+180, shift=(#1:#2)}}

\newcommand{\beq}{\begin{equation}}
\newcommand{\eeq}{\end{equation}}
\newcommand{\beqa}{\begin{eqnarray}}
\newcommand{\eeqa}{\end{eqnarray}}

\newcommand{\<}{\langle}
\renewcommand{\>}{\rangle}

\def\<{\langle}
\def\>{\rangle}

\begin{document}

\title{Higher-order corrections to the critical dynamics of kinetically constrained models}

\author{Gianmarco Perrupato}
\affiliation{Department of Computing Sciences, Bocconi University, 20136 Milano, Italy}

\author{Vittorio Messina}
\affiliation{Dipartimento di Fisica, Sapienza Universit\`a di Roma, P.le A. Moro 5, 00185 Rome, Italy}

\author{Tommaso Rizzo}
\affiliation{Institute of Complex Systems (ISC) - CNR, Rome unit, P.le A. Moro 5, 00185 Rome, Italy}

\begin{abstract}
We study subleading corrections to the critical dynamics of Fredrickson-Andersen kinetically constrained models on the Bethe lattice. Previous work showed that, close to the ergodicity-breaking transition, the leading relaxation of the persistence is governed by asymptotic equations equivalent to those of Mode-Coupling Theory. Here we go beyond this leading description and compute analytically the first correction to the critical decay. For fixed-facilitation continuous transitions, where the persistence vanishes at the critical point, we determine the leading critical amplitude and, under a local re-equilibration assumption, the first subleading amplitude, leaving only a microscopic time scale to be fixed when comparing with simulations. For mixed-facilitation models, we use an averaged factorization approximation to estimate the first correction along the continuous critical line. For lattices with coordination number $z\geq 4$, this approximation predicts that the correction amplitude diverges as the tricritical point is approached. This divergence signals the breakdown of the regular power-law expansion and the crossover to logarithmic relaxation. The analytical predictions are compared with numerical simulations, showing that the first correction significantly improves the description of the relaxation at accessible times.
\end{abstract}

\maketitle

\section{Introduction}

Understanding the mechanisms responsible for the dramatic slowing down of glassy systems remains a central problem in statistical physics. Kinetically constrained models (KCMs) provide a minimal framework to investigate this question~\cite{ritort2003glassy,garrahan2011kinetically}. In these models the equilibrium measure is simple, often completely factorized, while the dynamics is made non-trivial by local kinetic constraints. As a consequence, slow relaxation and glassy phenomenology can arise from purely dynamical mechanisms, without the need for an underlying thermodynamic singularity.

A prototypical example is the Fredrickson-Andersen model (FAM)~\cite{fredrickson1984kinetic,fredrickson1985facilitated}. In this model Ising spins evolve through a single-spin dynamics satisfying detailed balance, but a spin is allowed to flip only if a sufficient number of its neighbors are in the facilitating state. Although the equilibrium distribution is trivial, the dynamics displays the same properties found in glasses, namely a two-step relaxation of the order parameter, diverging relaxation times and, on mean-field geometries, genuine ergodicity breaking~\cite{sellitto2005facilitated,sellitto2010dynamic,ikeda2015fredrickson}. This phenomenology, also found in other KCMs, motivates the conjecture that the presence of thermodynamic singularities is not a logical necessity for glassiness. 

In this work, we consider the FAM on the Bethe lattice, or equivalently on random regular graphs in the thermodynamic limit. The locally tree-like structure of these graphs makes the model analytically tractable by cavity methods, while preserving the finite-connectivity character of the kinetic constraint. On the Bethe lattice, the FAM exhibits an ergodicity-breaking transition associated with the appearance of an extensive cluster of permanently blocked spins. This transition is closely related to bootstrap percolation and to the $k$-core problem on random graphs~\cite{chalupa1979bootstrap,schwarz2006onset,toninelli2005cooperative}. The corresponding dynamical order parameter is the persistence function, which measures the fraction of all sites that were initially down and have not flipped by time \(t\). 

Several aspects of the FAM on the Bethe lattice have been clarified in recent works. The static structure of the ergodicity-broken phase was studied in Ref.~\cite{perrupato2023thermodynamics}, where the cavity method was used to compute observables such as the self-overlap, the configurational entropy and the spin-glass susceptibility. In particular, although the global equilibrium measure is factorized, the restriction to a dynamically connected component produces non-trivial correlations among the spins. This provides a static characterization of the glassy phase generated by kinetic constraints.

The critical dynamics of KCMs on the Bethe lattice was subsequently analyzed in Ref.~\cite{FAdyn}. There it was shown that the relaxation of the persistence close to the critical point is governed by asymptotic dynamical equations equivalent to the equations of Mode-Coupling Theory (MCT)~\cite{gotze1987glass,gotze2008complex}. This result provides analytical predictions for the critical exponents and scaling laws of the persistence, in agreement with numerical simulations. The same general strategy was later extended to the Kob-Andersen model in Ref.~\cite{KAdyn}, showing that the emergence of MCT-like critical dynamics is not restricted to the FAM but is a more general feature of mean-field KCMs.

The leading critical theory captures the dominant asymptotic decay close to the plateau. However, in numerical simulations, and more generally at accessible time scales, the leading term alone is not always sufficient to describe the relaxation quantitatively. This naturally raises the question of whether the dynamical theory can be pushed beyond the leading asymptotic order. The aim of the present work is to address this question by computing the first subleading corrections to the critical persistence.

The starting point of our approach is the dynamical hierarchy introduced in the derivation of the leading theory~\cite{FAdyn}. Here we show that in the case of FAM with continuous transition, for which the plateau value of the persistence vanishes at the critical point, the same organization can be extended one step further, allowing us to compute the first correction to the critical decay. In the case of FAM with continuous transition the physical persistence is quadratic in the cavity persistence, and its leading critical decay is of the form $(t/t_0)^{-2a}$~\cite{FAdyn}. We show that the first correction has the form
\begin{equation}
    \phi(t)
    =
    A (t/t_0)^{-2a}
    +
    B (t/t_0)^{-3a}
    +
    o(t^{-3a}) ,
\end{equation}
where the exponent $a$ and the coefficients $A$ and $B$ are computed analytically. The microscopic time scale $t_0$ is the only parameter fitted from the numerical data. 

We then extend the analysis to mixed-facilitation models. In these models different sites have different facilitation parameters, and the phase diagram contains a line of continuous transitions ending at a tricritical point. Along this line, we close the two-switch contribution using an averaged factorization approximation. The resulting first subleading amplitude is an estimate within this approximation, whose description of the relaxation at accessible times is compared with simulations.

Finally, we discuss the tricritical point. At this point the usual power-law critical decay is replaced by logarithmic relaxation, as expected for a higher-order MCT singularity~\cite{gotze1989logarithmic,gotze2000universal,dawson2000higher}. By rewriting the dynamical equations in terms of the slow variable $\log t$, we construct an asymptotic expansion for the persistence and show that the inclusion of the two-switch contribution improves the agreement with numerical simulations.

The paper is organized as follows. In Sec.~\ref{sec:model} we recall the Fredrickson-Andersen model on the Bethe lattice and the leading critical behavior of the persistence. In Sec.~\ref{sec:fixed_facilitation} we derive the first subleading correction for fixed-facilitation continuous models and compare the result with numerical simulations. In Sec.~\ref{sec:mixed} we extend the computation to mixed-facilitation models along their continuous critical line. In Sec.~\ref{sec:tricritical} we discuss the tricritical point and the corresponding logarithmic expansion. In Sec.~\ref{sec:aeff} we test the logarithmic expansion using the effective exponent. In Sec.~\ref{sec:discontinuous} we explain why discontinuous transitions require additional information beyond the averaged persistence. We conclude in Sec.~\ref{sec:conclusions}.

\section{Model and leading critical behavior}
\label{sec:model}

In this section we recall the definition of the Fredrickson-Andersen model on the Bethe lattice and the leading critical behavior of the persistence. The discussion is kept brief, since the leading dynamical theory was developed in Ref.~\cite{FAdyn}. Here we mainly fix the notation and recall the results that will be needed in the computation of the subleading corrections.

We consider a Bethe lattice with fixed connectivity $z$, namely a random regular graph in the thermodynamic limit. On each site $i$ there is an Ising spin $s_i=\pm 1$. The initial condition is drawn from a factorized equilibrium measure: each spin is in the down state, $s_i=-1$, with probability $p$, and in the up state, $s_i=+1$, with probability $1-p$. The subsequent dynamics satisfies detailed balance with respect to this factorized measure, but is subject to a kinetic constraint. A spin is allowed to flip only if at least $f$ of its $z$ neighbors are in the up state. The integer $f$ is the facilitation parameter.

The central observable is the persistence function. We define the local persistence $\phi_i(t)$ as
\begin{equation}
    \phi_i(t)=
    \begin{cases}
    1, & s_i(t')=-1 \quad \text{for all } 0\leq t'\leq t,\\
    0, & \text{otherwise}.
    \end{cases}
\end{equation}
The average persistence is
\begin{equation}
    \phi(t)=\frac{1}{N}\sum_{i=1}^N \phi_i(t).
\end{equation}
Thus, \(\phi(t)\) is the fraction of all sites that were initially down and have not flipped by time \(t\). On the Bethe lattice, for suitable values of $z$ and $f$, the model displays an ergodicity-breaking transition. For $p>p_c$, a finite fraction of spins remains permanently blocked, and the persistence approaches a nonzero plateau. At $p=p_c$, the plateau vanishes for a continuous transition and is nonzero for a discontinuous transition.

The plateau can be computed through the standard connection with bootstrap percolation. A down spin is permanently blocked if it belongs to a self-sustained cluster of down spins such that the kinetic constraint can never be satisfied. Equivalently, a site is blocked if it has at least $z-f+1$ blocked neighbors in the down state. To write the corresponding equations compactly, we introduce the binomial functional
\begin{equation}
\label{eq:defF}
    F(P,k,r)
    \equiv
    \sum_{\ell=r}^{k}
    \binom{k}{\ell}
    P^\ell(1-P)^{k-\ell}.
\end{equation}
Thus $F(P,k,r)$ is the probability that at least $r$ out of $k$ independent branches are blocked, each with probability $P$. On a locally tree-like graph the bootstrap-percolation condition leads to closed cavity equations. We denote by $\hat\phi_{\rm plat}$ the cavity probability that a site is blocked down when one of its neighbors is conditioned to be blocked down. Then
\begin{equation}
\label{eq:cavity_plateau_F}
    \hat\phi_{\rm plat}
    =
    p\,F(\hat\phi_{\rm plat},z-1,z-f),
\end{equation}
and the corresponding site plateau is
\begin{equation}
\label{eq:site_plateau_F}
    \phi_{\rm plat}
    =
    p\,F(\hat\phi_{\rm plat},z,z-f+1).
\end{equation}
These equations determine both the critical point and the plateau value. Depending on the facilitation parameter, the transition can be discontinuous or continuous.

In the following we will be mainly interested in continuous transitions. For the Fredrickson-Andersen model with fixed facilitation, this case corresponds to
\begin{equation}
    f=z-1 .
\end{equation}
In terms of Eq.~\eqref{eq:cavity_plateau_F}, the cavity plateau equation becomes $\hat\phi_{\rm plat}=p\,F(\hat\phi_{\rm plat},z-1,1)$. The critical point is then
\begin{equation}
    p_c=\frac{1}{z-1},
\end{equation}
and the transition is continuous, namely
\begin{equation}
    \hat\phi_{\rm plat}=0,
    \qquad
    \phi_{\rm plat}=0
\end{equation}
at $p=p_c$.

To study the dynamics close to the transition, it is useful to introduce the cavity persistence $\hat\phi(t)$. This is the probability that a site remains in the down state up to time $t$ when one of its neighbors is conditioned to be blocked down. The leading critical dynamics of $\hat\phi(t)$ was derived in Ref.~\cite{FAdyn}. At the continuous transition one finds
\begin{equation}
    \hat\phi(t)
    =
    (t/t_0)^{-a}
    +
    o(t^{-a}),
    \qquad
    t\gg 1,
\end{equation}
where $t_0$ is a microscopic time scale. The exponent $a$ is determined by the Mode-Coupling-Theory relation
\begin{equation}
    \frac{\Gamma^2(1-a)}{\Gamma(1-2a)}
    =
    \lambda .
\end{equation}
For the continuous Fredrickson-Andersen models with $f=z-1$, the exponent parameter is
\begin{equation}
    \lambda=\frac{1}{2},
\end{equation}
and therefore
\begin{equation}
    a=0.395263\ldots .
\end{equation}
In particular, the exponent is independent of the connectivity $z$ in this family of continuous models.

For $f=z-1$, two down neighbors suffice to block a site. If the same two neighbors remain down throughout $[0,t]$, they form a blocking set for the entire interval. At criticality, the probability that the site is initially down and that at least two of its $z$ neighbors remain down throughout the interval gives the zero-switch contribution
\begin{equation}
\label{eq:site_persistence_F_leading}
    \phi_b^{(0)}(t)=p_c F\!\left(\hat{\phi}(t),z,2\right).
\end{equation}
A site can also remain blocked while the neighbors that block it change. As shown below, the one-switch contribution first enters at order $\hat{\phi}^3(t)$. The zero-switch term therefore fixes the leading behavior of the full site persistence. Using $p_c=1/(z-1)$, we obtain
\begin{equation}
    \phi(t)=\frac{z}{2}\hat{\phi}^2(t)
    +O\!\left(\hat{\phi}^3(t)\right).
\end{equation}
As a consequence, the leading decay of the site persistence is not $t^{-a}$ but rather
\begin{equation}
    \phi(t)
    =
    \frac{z}{2}(t/t_0)^{-2a}
    +
    o(t^{-2a}).
\end{equation}
This doubling of the exponent is also found at the continuous
transition of the Kob--Andersen model~\cite{KAdyn}.

In the derivation of the leading theory one also introduces the blocked persistence $\phi_b(t)$, namely the fraction of all sites that were initially down and remained dynamically blocked throughout $[0,t]$. Similarly, one defines the blocked cavity persistence $\hat\phi_b(t)$. The difference between persistence and blocked persistence is subleading in the critical regime. More precisely,
\begin{equation}
    \hat\phi(t)-\hat\phi_b(t)
    =
    O(t^{-a-1}),
\end{equation}
and an analogous relation holds for the site quantities. Since $a<1/2$ in the continuous models considered here, this difference is smaller than the first subleading correction that we will compute below. We can therefore work with the blocked cavity persistence when deriving the asymptotic expansion of $\hat\phi(t)$.

We now introduce the switch decomposition of the blocked persistence, which will be the main tool of the following sections. Consider a spin that is blocked at a given time because the kinetic constraint is not satisfied. A blocking set is a subset of its neighbors whose state is sufficient to keep the spin blocked. More precisely, for the Fredrickson-Andersen model with facilitation $f$ on a graph of connectivity $z$, a down spin is blocked whenever it has fewer than $f$ up neighbors, or equivalently at least $z-f+1$ down neighbors. Any set of $z-f+1$ down neighbors is a minimal blocking set. If several such subsets are present at the same time, the minimal blocking set is not unique; in what follows, the switch decomposition should be understood as a classification of the possible blocking histories according to the changes of such minimal sets. 

\begin{figure*}[t]
\centering
\begin{tikzpicture}[
    scale=1.0,
    timeaxis/.style={->, thick},
    active/.style={line width=2.2pt},
    inactive/.style={line width=0.4pt, dashed},
    switch/.style={densely dotted, line width=0.8pt},
    lab/.style={font=\small},
    title/.style={font=\small\bfseries}
]

\begin{scope}[shift={(0,0)}]
\node[title] at (2.4,0.7) {$0$-switch};

\draw[timeaxis] (0,0) -- (4.8,0) node[right,lab] {$t$};
\node[lab] at (0,-0.28) {$0$};
\node[lab] at (4.55,-0.28) {$t$};

\node[lab] at (-0.3,-0.7) {$j_1$};
\node[lab] at (-0.3,-1.2) {$j_2$};
\node[lab] at (-0.3,-1.7) {$j_3$};

\draw[inactive] (0,-0.7) -- (4.5,-0.7);
\draw[inactive] (0,-1.2) -- (4.5,-1.2);
\draw[inactive] (0,-1.7) -- (4.5,-1.7);

\draw[active] (0,-0.7) -- (4.5,-0.7);
\draw[active] (0,-1.2) -- (4.5,-1.2);

\node[lab] at (2.25,-2.25) {$\{j_1,j_2\}$};
\end{scope}

\begin{scope}[shift={(6.2,0)}]
\node[title] at (2.4,0.7) {$1$-switch};

\draw[timeaxis] (0,0) -- (4.8,0) node[right,lab] {$t$};
\node[lab] at (0,-0.28) {$0$};
\node[lab] at (2.25,0.38) {$t_1$};
\node[lab] at (4.55,-0.28) {$t$};

\draw[switch] (2.25,0.15) -- (2.25,-2.0);

\node[lab] at (-0.3,-0.7) {$j_1$};
\node[lab] at (-0.3,-1.2) {$j_2$};
\node[lab] at (-0.3,-1.7) {$j_3$};

\draw[inactive] (0,-0.7) -- (4.5,-0.7);
\draw[inactive] (0,-1.2) -- (4.5,-1.2);
\draw[inactive] (0,-1.7) -- (4.5,-1.7);

\draw[active] (0,-0.7) -- (2.25,-0.7);
\draw[active] (0,-1.2) -- (4.5,-1.2);
\draw[active] (2.25,-1.7) -- (4.5,-1.7);

\node[lab] at (1.1,-2.25) {$\{j_1,j_2\}$};
\node[lab] at (3.35,-2.25) {$\{j_2,j_3\}$};
\end{scope}

\begin{scope}[shift={(12.4,0)}]
\node[title] at (2.4,0.7) {$2$-switch};

\draw[timeaxis] (0,0) -- (4.8,0) node[right,lab] {$t$};
\node[lab] at (0,-0.28) {$0$};
\node[lab] at (1.5,0.38) {$t_1$};
\node[lab] at (3.0,0.38) {$t_2$};
\node[lab] at (4.55,-0.28) {$t$};

\draw[switch] (1.5,0.15) -- (1.5,-2.0);
\draw[switch] (3.0,0.15) -- (3.0,-2.0);

\node[lab] at (-0.3,-0.7) {$j_1$};
\node[lab] at (-0.3,-1.2) {$j_2$};
\node[lab] at (-0.3,-1.7) {$j_3$};

\draw[inactive] (0,-0.7) -- (4.5,-0.7);
\draw[inactive] (0,-1.2) -- (4.5,-1.2);
\draw[inactive] (0,-1.7) -- (4.5,-1.7);

\draw[active] (0,-0.7) -- (1.5,-0.7);
\draw[active] (3.0,-0.7) -- (4.5,-0.7);

\draw[active] (0,-1.2) -- (3.0,-1.2);

\draw[active] (1.5,-1.7) -- (4.5,-1.7);

\node[lab] at (0.75,-2.25) {$\{j_1,j_2\}$};
\node[lab] at (2.25,-2.25) {$\{j_2,j_3\}$};
\node[lab] at (3.75,-2.25) {$\{j_1,j_3\}$};
\end{scope}

\end{tikzpicture}
\caption{
Schematic representation of the switch decomposition for a Fredrickson-Andersen model with \(z=3\) and \(f=2\), for which a minimal blocking set contains two down neighbors. Time runs from left to right and each horizontal line represents one neighbouring branch of the central spin. Thick segments indicate neighbors that remain in the blocking state during the corresponding time interval. A zero-switch history has a minimal blocking set that persists for the whole interval. In a one-switch or two-switch history the spin remains blocked, but the minimal blocking set changes once or twice. The figure is only illustrative; for general \(z\) and \(f\), a minimal blocking set contains \(z-f+1\) neighbors.
}
\label{fig:switch_decomposition}
\end{figure*}
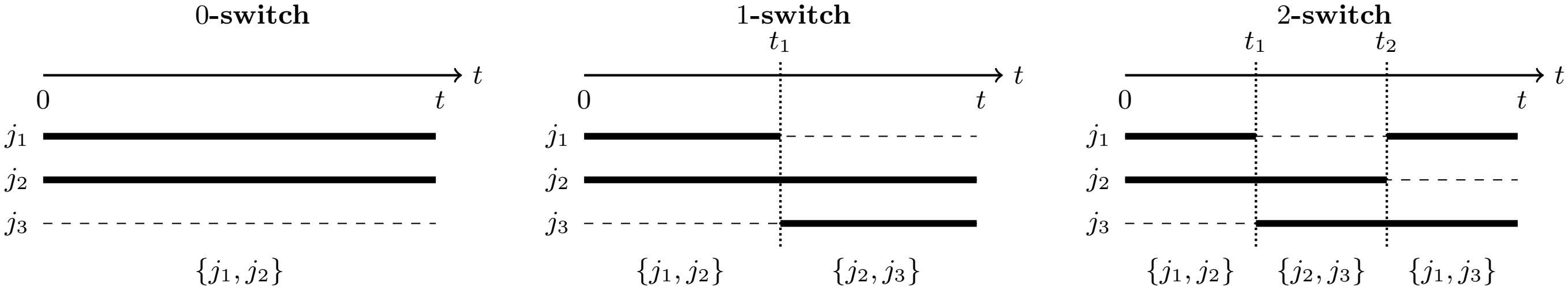

Given a spin that remains blocked during the whole time interval $[0,t]$, we say that it gives a zero-switch contribution if there exists a minimal blocking set that remains present throughout the whole interval. It gives a one-switch contribution if no minimal blocking set persists throughout $[0,t]$, but its blocking can be described by one minimal blocking set up to an intermediate time and by a different minimal blocking set afterwards. More generally, $\phi_b^{(n)}(t)$ denotes the contribution of blocked spins for which $n$ is the minimum number of changes of minimal blocking set needed to cover $[0,t]$ (see Fig.~\ref{fig:switch_decomposition}). Each history is counted once, even if several choices of blocking sets realize this minimum. The corresponding cavity quantities are denoted by $\hat\phi_b^{(n)}(t)$. Thus, formally,
\begin{equation}
\label{eq:switch_decomposition}
    \phi_b(t)
    =
    \sum_{n\geq 0}\phi_b^{(n)}(t),
    \qquad
    \hat\phi_b(t)
    =
    \sum_{n\geq 0}\hat\phi_b^{(n)}(t).
\end{equation}
When the expansion is truncated at a finite order, the remaining higher-switch contributions will be denoted by $\Delta\phi_b(t)$ and $\hat\Delta(t)$.


We will also consider mixed-facilitation models at generic connectivity $z$. In the case studied below, a fraction $c$ of the sites has facilitation $f_1=z-1$, while the remaining fraction $1-c$ has facilitation $f_2=z-2$. For $z\geq4$, this model interpolates between the pure continuous fixed-facilitation model at $c=1$ and a tricritical point at $c=1/2$. Along the continuous critical line, which exists for $c>1/2$, one has
\begin{equation}
    p_c=\frac{1}{c\, (z-1)}.
\end{equation}
The leading critical behavior is again governed by a Mode-Coupling-like equation, but the exponent parameter depends on $c$:
\begin{equation}
    \lambda=\frac{1}{2c}.
\end{equation}
Equivalently, the exponent $a$ is fixed by
\begin{equation}
    \frac{\Gamma^2(1-a)}{\Gamma(1-2a)}
    =
    \frac{1}{2c}.
\end{equation}
For $c=1$ one recovers the fixed-facilitation continuous model with $f=z-1$. As $c\to1/2^+$, the exponent $a$ tends to zero. For $z\geq4$, the relaxation at the endpoint is logarithmic.

The goal of the following sections is to go beyond the leading expressions recalled here. We will show that the dynamical hierarchy underlying the leading theory can be extended to include two-switch histories. This allows us to compute the first subleading correction to the continuous critical decay,
\begin{equation}
    \phi(t)
    =
    A(t/t_0)^{-2a}
    +
    B(t/t_0)^{-3a}
    +
    o(t^{-3a}),
\end{equation}
with coefficients $A$ and $B$ determined analytically.

\section{Subleading corrections for fixed facilitation}
\label{sec:fixed_facilitation}

\subsection{Switch hierarchy and cavity equation}
\label{sec:continuous}

The switch decomposition introduced in Sec.~\ref{sec:model} becomes useful because close to the critical point the different contributions are hierarchically ordered. The leading theory is based on the numerical observation \cite{FAdyn,KAdyn}
\begin{equation}
\label{eq:leading_switch_hierarchy}
1 \gg \phi_b^{(0)}(t)-\phi_{\rm plat} \gg \phi_b^{(1)}(t) \gg \Delta \phi_b(t),
\qquad t\gg 1 .
\end{equation}
The quantities $\phi_b^{(0)}(t)$ and $\phi_b^{(1)}(t)$ can be expressed exactly in terms of the cavity persistence $\hat\phi(t)$. This gives $\phi_b^{(0)}(t)\propto t^{-2a}$ and $\phi_b^{(1)}(t)\propto t^{-3a}$, so that the first two inequalities in Eq.~\eqref{eq:leading_switch_hierarchy} can be verified \emph{a posteriori}. Numerical simulations further suggest the more general large-time hierarchy
\begin{equation}
\label{eq:general_switch_hierarchy}
 1 \gg \phi_b^{(0)}(t)-\phi_{\rm plat} \gg \phi_b^{(1)}(t) \gg \phi_b^{(2)}(t)\gg \phi_b^{(3)}(t) \gg \dots .
\end{equation}
If all the $n$-switch contributions could be written exactly in terms of $\hat\phi(t)$, this hierarchy would provide a systematic expansion of the critical dynamics in powers of $1/t^a$. For the cavity contributions we assume an analogous hierarchy. For some classes of diagrams, the contribution to $\hat{\phi}_b^{(n)}(t)$ can be computed explicitly and is of order $t^{-(n+1)a}$. Other contributions cannot be reduced to functions of the averaged cavity persistence without an additional assumption. Below we formulate the required factorization hypothesis and use it to compute the first correction. For reasons that will be clear later, these computations are controlled for continuous transitions.

In order to proceed let us consider the case $f=z-1$ characterized by a continuous transition.
To obtain the first correction, we expand the zero- and one-switch cavity contributions through order $t^{-3a}$ and include the leading two-switch contribution, which enters at the same order. 

We have
\begin{equation}
\label{eq:hierarCav}
\hat{\phi}_{b}(t)=\hat{\phi}_{b}^{(0)}(t)+\hat{\phi}_{b}^{(1)}(t)+\hat{\phi}_{b}^{(2)}(t)+\hat{\Delta} (t).
\end{equation}
The zero-switch blocked persistence for continuous transitions ($f=z-1$) is given by \cite{FAdyn}:
\begin{equation}
\label{eq:zero_switch_cavity_F}
\hat{\phi}_{b}^{(0)}(t)=p\,F(\hat{\phi}(t),z-1,1).
\end{equation}
For $z=4$ and $f=3$, the following diagram illustrates a zero-switch history in which the indicated free neighbour remains down throughout $[0,t]$.

\begin{equation}
\begin{gathered}
\scalebox{0.6}{
\begin{tikzpicture}
\node[label=below:{}, shape=circle,semithick, scale=1,fill=black!28,draw] (A) at (0,0) [right] {};
\draw[black,thick] (A) -- +(180:4.5\nodeDist);
\draw[black,thick,densely dashed] (A) -- +(135:4.5\nodeDist);
\draw[black,thick,densely dashed] (A) -- +(225:4.5\nodeDist);
\draw[black,thick] (A) -- +(0:3\nodeDist);
\end{tikzpicture}
}
\end{gathered}
\label{eq:phi0graph}
\end{equation}

The solid leg on the right represents the neighbour that is conditioned to remain blocked in the cavity graph. For \(z=4\) and \(f=3\), the central spin is blocked if it has at least two down neighbors. With one neighbour held down, one additional down neighbour suffices to block the central spin. The solid leg on the left represents such an additional branch, which remains down during the whole interval \([0,t]\). The dashed legs denote the remaining branches, whose histories are unrestricted and are summed over.

At the continuous critical point, $p_c=1/(z-1)$, the cavity persistence $\hat{\phi}(t)$ tends to zero at long times. Expanding Eq.~\eqref{eq:zero_switch_cavity_F} in powers of $\hat{\phi}(t)$ gives
\begin{equation}
\label{eq:expPhib}
\hat{\phi}_{b}^{(0)}(t)=\hat{\phi}(t)-\frac{1}{2}(z-2)\,\hat{\phi}^2(t)+\frac{1}{6}\,(z-2)\,(z-3)\,\hat{\phi}^3(t)+\dots
\end{equation}
At this point we would like to substitute \eqref{eq:expPhib} into \eqref{eq:hierarCav} to write a closed equation for $\hat{\phi}$. As discussed in Sec.~\ref{sec:model}, $\hat{\phi}-\hat{\phi}_b\approx t^{-a-1}$. Therefore, if $\hat{\phi}_b^{(n)}(t) \propto t^{-(n+1)a}$, we can approximate $\hat{\phi}\approx \hat{\phi}_b$ up to $n$-switch contributions as long as $a+1>(n+1)a$. In this case, we have $a\approx 0.39526$ \cite{FAdyn}, so the highest $n$ we can take is $n=2$, which gives a contribution of order $t^{-3a}$.  

Substituting \eqref{eq:expPhib} into \eqref{eq:hierarCav}, and writing $\hat{\phi}\approx \hat{\phi}_b$, the linear term of \eqref{eq:expPhib} cancels with the LHS. Truncating at order $t^{-3a}$ we get:
\begin{equation}
\begin{split}
0=&-\frac{1}{2}(z-2)\,\hat{\phi}^2(t)+\frac{1}{6}(z-2)\,(z-3)\,\hat{\phi}^3(t)\\& +\hat{\phi}_b^{(1)}(t)+\hat{\phi}_b^{(2)}(t).
\end{split}
\end{equation}
In order to close the equation, we have to express $\hat{\phi}_b^{(1)}$ and $\hat{\phi}_b^{(2)}$ in terms of the cavity persistence $\hat{\phi}$. 

For $f=z-1$, a single free neighbour in the down state suffices to block the cavity spin. In a history with exactly one switch, every initially down free neighbour must flip before $t$, since any one of them could otherwise keep the cavity spin blocked throughout $[0,t]$. Let $t'$ be the time at which the last of these neighbours flips for the first time. There are $z-1$ choices for this neighbour. For a given choice, $[-d\hat{\phi}(t')/dt']\,dt'$ is the probability that the neighbour starts down and first flips between $t'$ and $t'+dt'$. Using the independence of the branches with the cavity spin held down, and multiplying by the probability $p$ that the cavity spin is initially down, we obtain
\begin{align}
&\hat{\phi}_b^{(1)}(t)
= p(z-1)\int_0^t dt'\,
  \left(-\frac{d\hat{\phi}(t')}{dt'}\right)
\label{eq:I1}\\
&\quad\times
\Bigl\{[1-\hat{\phi}(t')]^{z-2}
-[1-\hat{\phi}(t')-\hat{\phi}(t-t')+\hat{\phi}(t)]^{z-2}\Bigr\}.
\notag
\end{align}

The first term in braces is the probability that none of the remaining $z-2$ neighbours stays down throughout $[0,t']$. From this we subtract the probability that each of these neighbours is up at least once in each of the two intervals $[0,t']$ and $[t',t]$. To compute this second term, consider a single neighbour. The probability that it fails to cover $[0,t']$ is $1-\hat{\phi}(t')$. From this we subtract the probability that it covers $[t',t]$ but not $[0,t]$, which by stationarity is $\hat{\phi}(t-t')-\hat{\phi}(t)$. This gives the probability that a single neighbour fails to cover either interval. Raising it to the power $z-2$, by independence of the cavity branches, gives the second term in braces. The difference between the two terms therefore counts histories in which at least one neighbour can take over at $t'$ and remain down until $t$. Even if several neighbours can take over, the history is counted only once. 

At the continuous critical point, $p_c=1/(z-1)$, we expand the difference in braces in Eq.~\eqref{eq:I1} through second order in $\hat{\phi}$. Together with the factor $-d\hat{\phi}(t')/dt'$, this gives the one-switch contribution through order $t^{-3a}$:
\begin{equation*}
\begin{aligned}
\hat{\phi}_b^{(1)}(t)
={}& (z-2)I^{(1)}(t)\\
&-(z-2)(z-3)
  \bigl[\hat{\phi}(t)I^{(1)}(t)+K(t)\bigr]\\
&+o(t^{-3a}),
\end{aligned}
\end{equation*}
where
\begin{equation}
\label{eq:defI1}
I^{(1)}(t)=\int_0^t dt'\left(-\frac{d\hat{\phi}(t')}{dt'}\right)
\bigl(\hat{\phi}(t-t')-\hat{\phi}(t)\bigr)
\end{equation}
and
\begin{equation*}
K(t)=\int_0^t dt'\left(-\frac{d\hat{\phi}(t')}{dt'}\right)
\bigl(\hat{\phi}(t-t')-\hat{\phi}(t)\bigr)^2.
\end{equation*}
At order $t^{-2a}$, the first term reproduces the one-switch contribution of Ref.~\cite{FAdyn}. At order $t^{-3a}$, expanding the prefactor $[1-\hat{\phi}(t)]^{z-3}$ of the earlier expression gives the term proportional to $\hat{\phi}(t)I^{(1)}(t)$. The additional subtraction proportional to $K(t)$ accounts for histories that admit more than one choice of the switching pair.

For $z=4$, $f=3$, the following diagram illustrates a one-switch blocking history for the cavity spin:

\begin{equation}
\begin{gathered}
\scalebox{0.6}{
\begin{tikzpicture}
\node[label=below:{}, shape=circle,semithick, scale=1,fill=black!28,draw] (A) at (0,0) [right] {};

\draw[black,thick] (A) -- +(180:1.5\nodeDist);
\path (A) ++(180:1.5\nodeDist) coordinate (A2);
\draw[black,thick,densely dashed] (A2) -- +(180:3\nodeDist);

\draw[black,thick,densely dashed] (A) -- +(135:1.5\nodeDist);
\path (A) ++(135:1.5\nodeDist) coordinate (A1);
\draw[black,thick] (A1) -- +(135:3\nodeDist);

\draw[black,thick,densely dashed] (A) -- +(225:4.5\nodeDist);

\draw[black,thick] (A) -- +(0:3\nodeDist);
\end{tikzpicture}
}
\end{gathered}
\label{eq:phi1graph}
\end{equation}
The solid leg on the right represents the neighbour conditioned to remain blocked in the cavity graph. For $z=4$ and $f=3$, it provides one of the two down neighbours needed to block the central spin. The horizontal branch on the left provides the other one until $t'$, when it is the last of the initially down free neighbours to flip for the first time. Neither of the other two free neighbours stays down throughout $[0,t']$. The upper-left branch stays down throughout $[t',t]$ and can therefore take over at $t'$. The lower-left branch may also stay down throughout $[t',t]$. If it does, either branch can take over, and Eq.~\eqref{eq:I1} counts the history only once.

\subsection{Two-switch contribution to the cavity persistence}
\label{subsec:two_switch_cavity}

The other term is the two-switch blocked cavity persistence, that for $z=4,f=3$ can be diagrammatically represented as follows:
\begin{equation}
\begin{gathered}
\scalebox{0.6}{
\begin{tikzpicture}
\node[label=below:{}, shape=circle,semithick, scale=1,fill=black!28,draw] (A) at (0,0) [right] {};
\draw[densely dashed,thick] (A) -- +(180:1.5\nodeDist);
\path (A) ++(180:1.5\nodeDist) coordinate (A2);
\draw[black,thick] (A2) -- +(180:1.5\nodeDist);
\path (A2) ++(180:1.5\nodeDist) coordinate (A3);
\draw[black,thick,densely dashed] (A3) -- +(180:1.5\nodeDist);

\draw[densely dashed,thick] (A) -- +(135:3\nodeDist);
\draw[black,thick] (A) -- +(135:1.5\nodeDist);
\path (A) ++(135:3\nodeDist) coordinate (A1);
\draw[black,thick] (A1) -- +(135:1.5\nodeDist);
\draw[black,thick,densely dashed] (A) -- +(225:4.5\nodeDist);
\draw[black,thick] (A) -- +(0:3\nodeDist);
\end{tikzpicture}
}
\end{gathered}
\quad+\quad
\begin{gathered}
\scalebox{0.6}{
\begin{tikzpicture}
\node[label=below:{}, shape=circle,semithick, scale=1,fill=black!28,draw] (A) at (0,0) [right] {};
\draw[densely dashed,thick] (A) -- +(180:1.5\nodeDist);
\path (A) ++(180:1.5\nodeDist) coordinate (A2);
\draw[black,thick] (A2) -- +(180:1.5\nodeDist);
\path (A2) ++(180:1.5\nodeDist) coordinate (A3);
\draw[black,thick,densely dashed] (A3) -- +(180:1.5\nodeDist);

\draw[densely dashed,thick] (A) -- +(135:4.5\nodeDist);
\draw[black,thick] (A) -- +(135:1.5\nodeDist);
\draw[black,thick,densely dashed] (A) -- +(225:4.5\nodeDist);
\path (A) ++(225:3\nodeDist) coordinate (A1);
\draw[black,thick] (A1) -- +(225:1.5\nodeDist);
\draw[black,thick] (A) -- +(0:3\nodeDist);
\end{tikzpicture}
}
\end{gathered}
=\,\,\hat{\phi}_b^{(2)}(t),
\label{eq:phi2graph}
\end{equation}
and it counts at time $t$ the probability that a cavity spin, defined as a spin with one neighbor conditioned to be blocked down, is blocked down because: 
\begin{enumerate}
    \item a neighbor $j_1$ is down from $0$ to $t_1<t$, and is free to move from $t_1$ to $t_2$, with $t_1<t_2<t$; 
    \item a neighbor $j_2$ is free to move from $t_1$ to $t_2$, and is down from $t_2$ to $t$;
    \item another neighbor is negative from $t_1$ to $t_2$;
    \item the other neighbors can flip.
\end{enumerate}
Suppose that $j_1\neq j_2$. In this case, the probability that $j_1$ flips between $t_1$ and $t_1+dt_1$ is $-(d \hat{\phi}(t_1)/dt_1) dt_1$. Due to the reversibility of the dynamics, the probability at the point $2.$ is equal to the probability that starting at time $t$ and moving backward in time, $j_2$ is negative from $t$ to $t_2$, and then flips from $t_2$ to $t_2-dt_2$, and it reads $d \hat{\phi}(t-t_2)/dt_2 dt_2$. Therefore for $j_1\neq j_2$, points $1.$ and $2.$ lead to a factorized contribution:
\begin{equation}
\label{eq:factExpr12}
\left(-\frac{d\hat{\phi}(t_1)}{dt_1}\right)\frac{d\hat{\phi}(t-t_2)}{dt_2}.
\end{equation}
For $j_1=j_2$, the two events occur on the same branch. We assume that, for the histories contributing at leading order at long times, the branch re-equilibrates locally between its first exit from the down state at $t_1$ and its last return to it at $t_2$. Under this assumption, the joint density is given to leading order by Eq.~\eqref{eq:factExpr12}.

If a frozen cluster is present, different free spins have different statistical properties, and the probabilities of the events in points 1 and 2 can depend on the site. We therefore restrict the calculation to continuous transitions. The difficulties that arise for discontinuous transitions are discussed in Sec.~\ref{sec:discontinuous}.

The neighbour in point 3 must stay down throughout $[t_1,t_2]$. If it also stays down throughout $[0,t_1]$ or $[t_2,t]$, a single switch suffices to keep the cavity spin blocked. We therefore start from $\hat{\phi}(t_2-t_1)$ and subtract the probabilities that this neighbour stays down throughout $[0,t_2]$ and $[t_1,t]$. A neighbour that stays down throughout $[0,t]$ has been subtracted twice, so we add back $\hat{\phi}(t)$. The resulting probability is
\begin{equation}
\hat{\phi}(t_2-t_1)-\hat{\phi}(t_2)-\hat{\phi}(t-t_1)+\hat{\phi}(t).
\end{equation}
With the factorization assumption stated above, the two diagrams give
\begin{equation}
\label{eq:I2}
\begin{split}
\hat{\phi}_{b}^{(2)}(t)\simeq{}& 2\,\binom{z-1}{z-3}\,p\,(1-\hat{\phi}(t))^{z-3}\,I^{(2)}(t)\\&+3!\,\binom{z-1}{z-4}\,p\,(1-\hat{\phi}(t))^{z-4}\,I^{(2)}(t),
\end{split}
\end{equation}
where the first summand corresponds to the case in which the neighbor blocked from $0$ to $t_1$ and the neighbor blocked from $t_2$ to $t$ coincide, while the second corresponds to the case in which they are different. The memory term $I^{(2)}(t)$ is:
\begin{multline}
\label{eq:defI2}
I^{(2)}(t)=\int_0^t dt_1\int_{t_1}^{t} dt_2\left(-\frac{d\hat{\phi}(t_1)}{dt_1}\right)\frac{d\hat{\phi}(t-t_2)}{dt_2}\\ \times \Big(\hat{\phi}(t_2-t_1)-\hat{\phi}(t_2)-\hat{\phi}(t-t_1)+\hat{\phi}(t)\Big).
\end{multline}
Given that $\hat{\phi}(t)$ is $O(t^{-a})$ this contribution is $O(t^{-3 \, a})$ and thus it is smaller than $\hat{\phi}_b^{(1)}(t) \propto t^{- 2 \, a}$ consistently with the generalized hierarchy. In the second diagram of Eq.~\eqref{eq:phi2graph}, each leg has at most one continuous segment. Generalizing the above computation one can argue that diagrams with this property can be always expressed in terms of $\hat{\phi}(t)$ and that each segment contributes a factor $1/t^{a}$, so that each additional switch contributes a factor $1/t^a$. Therefore the diagrams of this type give a contribution $1/t^{(n+1) \, a}$ to $\hat{\phi}_b^{(n)}$ consistently with the generalized hierarchy at all orders.

In the first diagram of Eq.~\eqref{eq:phi2graph}, the two outer segments belong to the same neighbour, which stays down until its first flip at $t_1$ and again from its last return at $t_2$ until $t$. If the joint probability for the two outer intervals decayed as $t^{-a}$, the middle interval would supply a further factor $t^{-a}$. The resulting two-switch contribution would then be of the same order as the one-switch term, $t^{-2a}$, contrary to the hierarchy assumed for the cavity contributions.

\paragraph{Local re-equilibration assumption.}
When a neighbour first flips up at $t_1$, its local environment necessarily permits the flip. This conditioning can affect the probability that the same neighbour returns to the down state at $t_2$ and remains down until $t$. We assume that, for the histories that dominate the two-switch contribution at long times, the branch loses memory of this conditioning during the interval $t_2-t_1$. Under this assumption, Eq.~\eqref{eq:factExpr12} gives the leading
joint density. The resulting contribution to $\hat{\phi}_b^{(2)}(t)$ scales as $t^{-3a}$, consistently with the switch hierarchy. Its amplitude depends on the local re-equilibration assumption.

\subsection{Asymptotic solution for the cavity persistence}
\label{subsec:cavity_solution}

Substituting Eqs.~\eqref{eq:expPhib}, \eqref{eq:I1} and \eqref{eq:I2} into Eq.~\eqref{eq:hierarCav}, setting $p=p_c=1/(z-1)$, and expanding all prefactors for small $\hat\phi(t)$, we obtain an equation whose leading non-trivial terms are of order $\hat\phi^2$. Dividing the resulting equation by the common factor $z-2$, and keeping all contributions up to order $O(\hat\phi^3)$, we find:
\begin{equation}
\label{eq:equaCorrCont}
\begin{aligned}
0={}&-\frac{1}{2}\hat{\phi}^2(t)
     +\frac{z-3}{6}\hat{\phi}^3(t)\\
   &+\bigl[1-(z-3)\hat{\phi}(t)\bigr]I^{(1)}(t)\\
   &+(z-2)I^{(2)}(t)-(z-3)K(t)+o(t^{-3a}).
\end{aligned}
\end{equation}
At this point, we write
\begin{equation}
\label{eq:asymptotphihat}
\hat{\phi}(t)= (t/t_0)^{-a}+\hat{\delta}\,(t/t_0)^{-2a}+O(t^{-3a}),
\end{equation}
and we substitute it into Eq.~\eqref{eq:equaCorrCont}. The terms of order $t^{-2a}$ reproduce the leading MCT equation and fix the exponent $a$, while the terms of order $t^{-3a}$ determine the first correction amplitude $\hat\delta$. We find 
\begin{equation}
I^{(1)}(t)\approx I_{12}\,(t/t_0)^{-2a}+I_{13}\,\hat{\delta}\,(t/t_0)^{-3a}
\end{equation}
and 
\begin{equation}
I^{(2)}(t)\approx I_{23}\,(t/t_0)^{-3a},
\end{equation}
where the constants $I_{12}$, $I_{13}$ and $I_{23}$ are dimensionless integrals obtained after inserting the ansatz into the memory terms and rescaling the integration variables by the final time $t$.
\begin{equation}
\label{eq:defI12}
I_{12}=1-\frac{\Gamma^2(1-a)}{\Gamma(1-2a)},
\end{equation}
\begin{equation}
\label{eq:defI13}
I_{13}=2-2\,\frac{\Gamma(1-a)\,\Gamma(1-2a)}{\Gamma(1-3a)}
\end{equation}
\begin{equation}
\label{eq:defI23}
I_{23}=
\frac{\Gamma(1-a)^3}{\Gamma(1-3a)}
-I_{12}+I_{13}-1.
\end{equation}
To evaluate $K(t)$ through order $t^{-3a}$, it suffices to insert the leading decay $\hat{\phi}(t)\sim(t/t_0)^{-a}$. Setting $s=t'/t$ gives $K(t)=K_a(t/t_0)^{-3a}+o(t^{-3a})$, with
\begin{equation}
\begin{aligned}
K_a
&=a\int_0^1 ds\,
  \frac{\bigl[(1-s)^{-a}-1\bigr]^2}{s^{1+a}}=\frac{1}{2}I_{13}-2I_{12}.
\end{aligned}
\end{equation}
At order $t^{-2a}$ we recover the equation that fixes the critical exponent:
\begin{equation}
\label{eq:eqfora}
\frac{\Gamma^2(1-a)}{\Gamma(1-2a)}=\frac{1}{2},
\end{equation}
which gives $a\approx 0.39526$, and implies:
\begin{equation}
I_{12}=\frac{1}{2},\quad I_{13}=4.09071\dots,\quad 
I_{23}=2.06804\dots
\end{equation}
At the next order, $t^{-3a}$, we obtain the equation for the correction coefficient $\hat{\delta}$ of the cavity persistence:
\begin{equation}
\label{eq:correctCoeffCavity}
\hat{\delta}=
\frac{(z-3)(3I_{13}-6I_{12}-1)-6(z-2)I_{23}}
     {6(I_{13}-1)}.
\end{equation}
Under the local re-equilibration assumption, Eq.~\eqref{eq:correctCoeffCavity} fixes the correction coefficient $\hat{\delta}$ once the exponent $a$ is determined from Eq.~\eqref{eq:eqfora}. The microscopic time scale $t_0$ remains the only parameter fitted to simulations.

\subsection{Site persistence and first correction}
\label{subsec:site_persistence_correction}

We now translate the cavity result into a prediction for the physical site persistence $\phi(t)$. For fixed facilitation $f=z-1$, a site is blocked whenever at least two of its neighbors are down. As a consequence the site persistence starts at order $\hat\phi^2$, and the first correction to the leading behavior $t^{-2a}$ is of order $t^{-3a}$.

At this order, three contributions have to be retained: the cubic term in the zero-switch site persistence, the correction $\hat\delta$ to the cavity persistence, and the one-switch site contribution. Higher-switch site contributions are of higher order in the present expansion and can be neglected. We write
\begin{equation}
\label{eq:hierar}
\phi_{b}(t)=\phi_{b}^{(0)}(t)+\phi_{b}^{(1)}(t)+\Delta (t),
\end{equation}
where the zero-switch term is
\begin{equation}
\label{eq:zero_switch_site_F}
\phi_{b}^{(0)}(t)=p\,F(\hat{\phi}(t),z,2).
\end{equation}

At $p=p_c$, the leading one-switch site contribution comes from histories in which one neighbour stays down throughout $[0,t]$ while two other neighbours exchange the blocking role. There are $z$ choices for the neighbour that stays down. Multiplying its persistence by the leading one-switch cavity contribution gives
\begin{equation}
\phi_b^{(1)}(t)
=z(z-2)\,\hat{\phi}(t)\,I^{(1)}(t)+o(t^{-3a}).
\end{equation}
The two-switch site contribution enters at higher order,
\begin{equation}
\phi_b^{(2)}(t)=o(t^{-3a}).
\end{equation}
The full expressions used for the comparison with simulations in Fig.~\ref{eq:1and2switch} are given in Appendix~\ref{app:site_switch_count}.

At the critical point, using $p_c=1/(z-1)$ and expanding for small $\hat\phi(t)$, the terms that contribute up to order $t^{-3a}$ give
\begin{equation}
\label{eq:NodePersExpansion}
\phi(t)\approx\frac{z}{2}\hat{\phi}^2(t)-\frac{z}{3}(z-2)\hat{\phi}^3(t)+z(z-2)\,\hat{\phi}(t)\,I^{(1)}(t).
\end{equation}
We therefore write
\begin{equation}
\phi(t)=\frac{z}{2}(t/t_0)^{-2a}+\delta\,(t/t_0)^{-3a}+O(t^{-a-1}),
\end{equation}
and substitute Eq.~\eqref{eq:asymptotphihat} and the leading value $I^{(1)}(t)=I_{12}(t/t_0)^{-2a}+o(t^{-2a})$ into Eq.~\eqref{eq:NodePersExpansion}. Using $I_{12}=1/2$, we obtain
\begin{equation}
\label{eq:delta_site}
\delta=\frac{z\,(z-2)}{6}+z\,\hat{\delta}, 
\end{equation}
where $\hat{\delta}$ is given in Eq.~\eqref{eq:correctCoeffCavity}. The site correction coefficient $\delta$ therefore inherits the local re-equilibration assumption through $\hat{\delta}$ and introduces no additional fit parameter.

\subsection{Numerical validation}
\label{subsec:numerical_validation}

\begin{figure*}[t]
\centering
\includegraphics[width=0.98\textwidth]{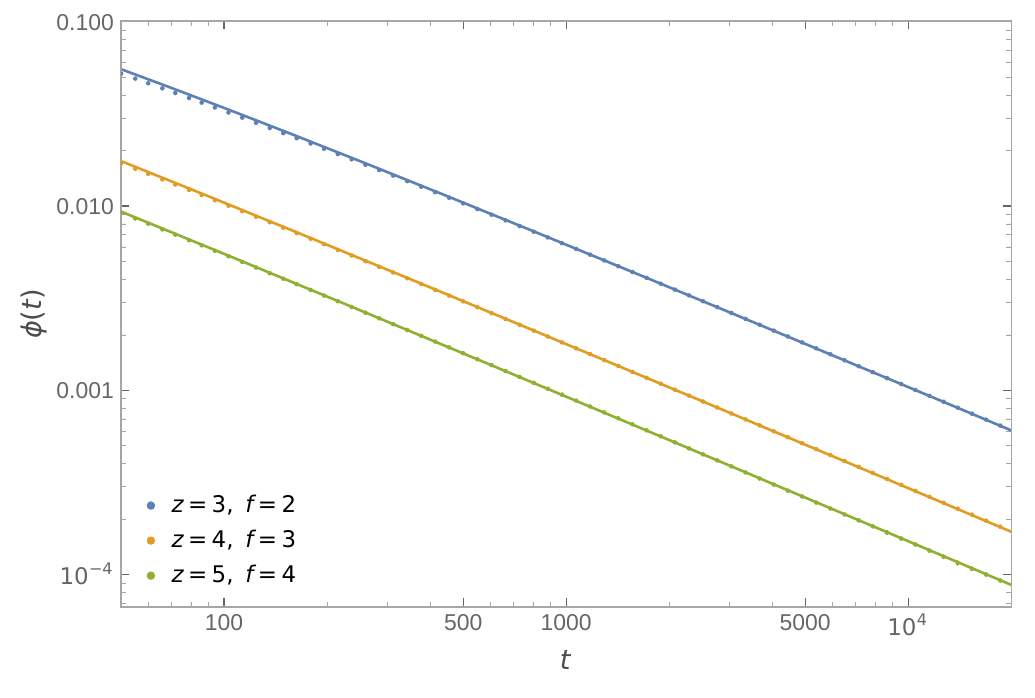}
\caption{
Critical relaxation of the site persistence $\phi(t)$ for the pure Fredrickson--Andersen models with $f=z-1$ at $p_c=1/(z-1)$. From top to bottom, points show means for $z=3,4$ (20 and 60 independent realizations, respectively, at $N=256\times10^6$) and $z=5$ (30 at $N=128\times10^6$). Error bars show pointwise 95\% bootstrap intervals. Solid lines represent the analytical prediction including the first correction, $\phi(t)=(z/2)(t/t_0)^{-2a}+\delta_z(t/t_0)^{-3a}$, with $a$ and $\delta_z$ fixed at their theoretical values. The sole fitted parameter is $t_0$, obtained by minimizing unweighted squared residuals in $\log\phi$ for the ensemble mean over $1000\leq t\leq5000$, yielding $t_0=1.04833,\ 0.144993,\ 0.0470497$ for $z=3,4,5$, respectively.}
\label{fig:continui}
\end{figure*}

\begin{figure}
\centering
\includegraphics[width=\columnwidth]{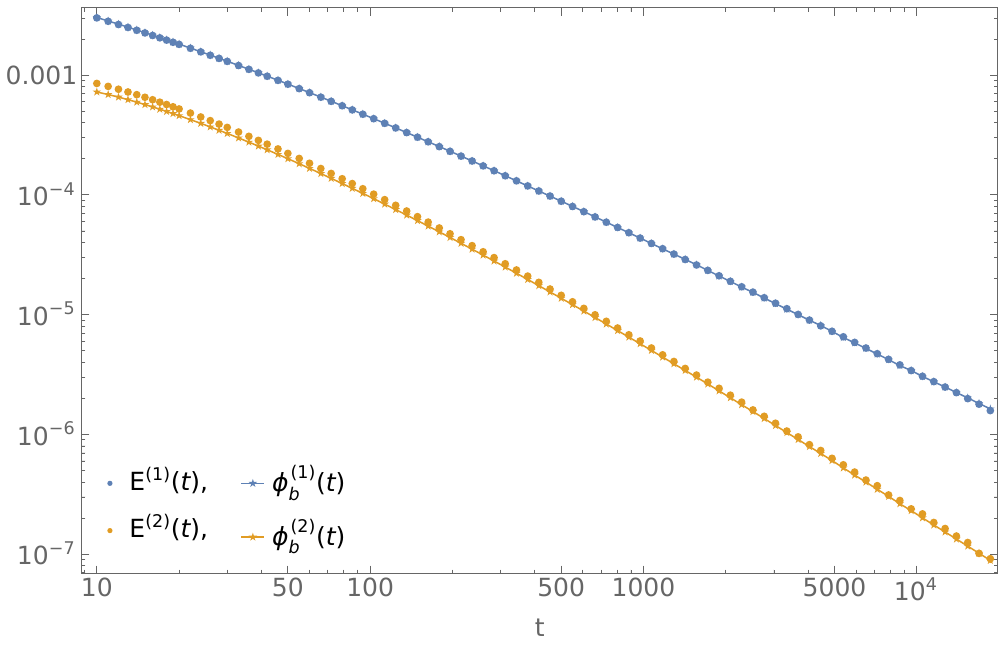}
\caption{One-switch and two-switch contributions to the site persistence for the pure $z=5$, $f=4$ model at $p_c=1/4$. Points show the fractions of all sites that were initially down and remain blocked up to time $t$ through exactly one switch, $E^{(1)}(t)$ (blue), or exactly two switches, $E^{(2)}(t)$ (orange), averaged over 100 independent realizations with $N=64\times10^6$ sites. Error bars show pointwise 95\% bootstrap intervals. Starred curves show the corresponding predictions from Eqs.~\eqref{eq:I1node} and~\eqref{eq:I2node}, evaluated using the cavity persistence inferred from the measured zero-switch contribution by inverting Eq.~\eqref{eq:zero_switch_site_F}.}

\label{eq:1and2switch}
\end{figure}

In Fig.~\ref{fig:continui} we compare numerical simulations with the analytical prediction for the leading-order correction to the persistence in fixed-facilitation continuous models. In Fig.~\ref{eq:1and2switch} we compare the analytical computation of the one-switch and two-switch contributions to the persistence with the numerical estimate of the fraction of one-switch and two-switch blocked spins. We infer the cavity persistence $\hat{\phi}(t)$ from the measured zero-switch site density $\phi_b^{(0)}(t)$ by inverting Eq.~\eqref{eq:zero_switch_site_F}. We use this cavity persistence to evaluate Eqs.~\eqref{eq:I1node} and~\eqref{eq:I2node}, applying the local re-equilibration approximation of Appendix~\ref{app:site_switch_count} to the two-switch contribution.

\begin{figure}
\centering
\includegraphics[width=\columnwidth]{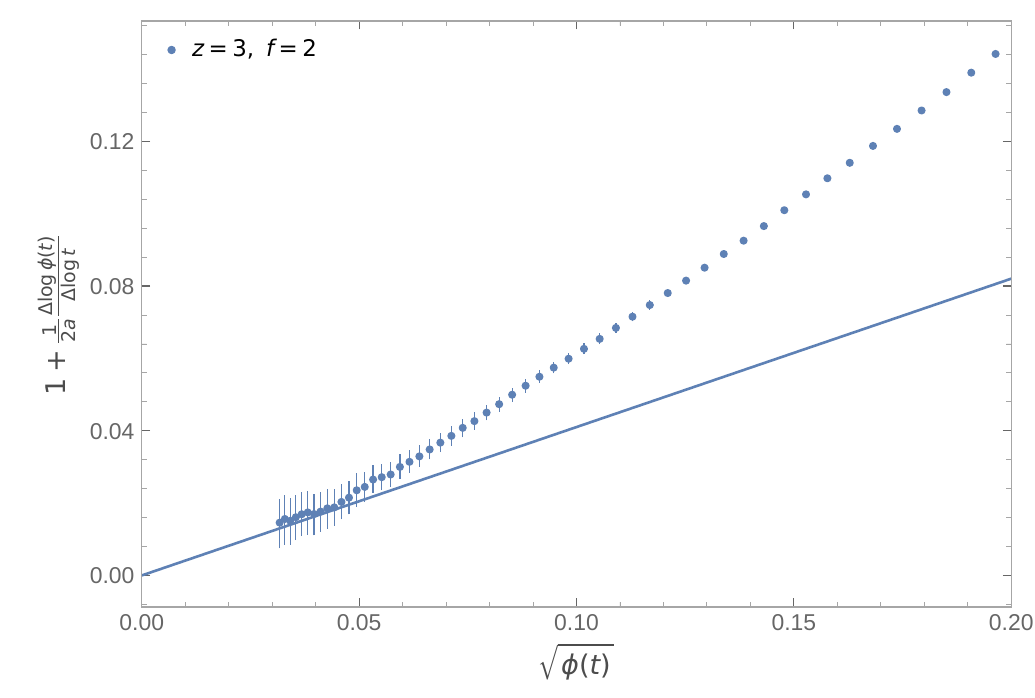}
\caption{Parametric test of the persistence correction for $z=3$, $f=2$, at $p_c=1/2$, using 20 independent realizations at $N=256\times10^6$. Filled circles show $1+(2a)^{-1}\Delta\log\phi/\Delta\log t$ against $\sqrt{\phi(t)}$. The persistence is averaged across realizations before taking logarithms or square roots. At each central observation $t_i$, the logarithmic derivative is estimated by a secant between $t_{i-6}$ and $t_{i+6}$, spanning twelve observation intervals. Error bars in both coordinates are marginal pointwise 95\% bootstrap intervals from 10,000 resamples of whole realizations; neighboring points are correlated. The solid straight line is the differential prediction in Eq.~\eqref{eq:parametric_persistence_correction}, retaining only the term proportional to $\sqrt{\phi(t)}$, with its theoretical slope and no fitted parameters. The finite secant intervals modify this first-order slope by less than $0.9\%$ over the displayed range; this estimator effect is not included in the line. No interpolation or fit of $t_0$ is used.}
\label{fig:parametric_exponent_z3}
\end{figure}

To examine the correction without fitting the time scale $t_0$, we also consider a parametric representation of the logarithmic derivative of the persistence. The asymptotic expansion implies
\begin{equation}
1+\frac{1}{2a}\frac{\mathrm{d}\log\phi(t)}{\mathrm{d}\log t}
=
-\frac{\delta_z}{z}\sqrt{\frac{2\phi(t)}{z}}
+o\!\left(\sqrt{\phi(t)}\right).
\label{eq:parametric_persistence_correction}
\end{equation}
Thus, when plotted against $\sqrt{\phi(t)}$, the first correction predicts a straight line through the origin with slope $-(\delta_z/z)\sqrt{2/z}$, independently of $t_0$. A pure leading-order power law would instead give zero. Figure~\ref{fig:parametric_exponent_z3} shows this comparison for $z=3$, for which the predicted slope is $0.410245\ldots$, using finite differences to estimate the logarithmic derivative. The late-time data are compatible with the predicted linear trend. Larger values of $\sqrt{\phi(t)}$ correspond to earlier times, where the data depart from the first-order asymptote and higher-order corrections may contribute.

\section{Mixed-facilitation models}
\label{sec:mixed}

In this section we estimate the first subleading correction to mixed-facilitation models at generic connectivity $z$ using an averaged factorization approximation for the two-switch contribution. We focus on the mixture in which a fraction $c$ of the sites has facilitation
\begin{equation}
    f_1=z-1,
\end{equation}
while the remaining fraction $1-c$ has facilitation
\begin{equation}
    f_2=z-2.
\end{equation}
The mixture has a continuous critical line for $c>1/2$. For $z\geq4$, the pure $f_2=z-2$ model has a discontinuous transition, and the continuous critical line ends at a tricritical point at $c=1/2$. The case $c=1$ reduces to the fixed-facilitation continuous model discussed in Sec.~\ref{sec:fixed_facilitation}.

Using the binomial functional $F$ defined in Eq.~\eqref{eq:defF}, the zero-switch functional of the mixed model for a cavity site, which has $z-1$ incoming branches, is
\begin{equation}
\label{eq:defTmixCavity}
T_{\rm cav}(P;c,z)=c\,F(P,z-1,1)+(1-c)\,F(P,z-1,2).
\end{equation}
The zero-switch blocked cavity persistence is therefore
\begin{equation}
\label{eq:zeroSwitchMixedGeneric}
\hat\phi_b^{(0)}(t)=p\,T_{\rm cav}(\hat\phi(t);c,z).
\end{equation}
Expanding for small $\hat\phi$ one obtains
\begin{multline}
\label{eq:TmixExpansion}
T_{\rm cav}(\hat\phi;c,z)=c(z-1)\hat\phi+
\frac{(z-1)(z-2)}{2}(1-2c)\hat\phi^2
\\ +\frac{(z-1)(z-2)(z-3)}{6}(3c-2)\hat\phi^3+O(\hat\phi^4).
\end{multline}
The continuous transition is determined by the cancellation of the linear term in the cavity equation, namely
\begin{equation}
\label{eq:pcMixedGeneric}
    p_c=\frac{1}{c(z-1)}.
\end{equation}
At $c=1/2$ the quadratic term vanishes. For $z\geq4$ the cubic term is nonzero, giving the tricritical point. For $z=3$, $T_{\rm cav}(P;1/2,3)=P$ and $p_c=1$, so the equilibrium configuration is entirely down and remains frozen. For $c>1/2$ the transition is continuous.

We now include the one-switch and two-switch contributions. For the latter, we use an averaged factorization approximation: the probabilities associated with two separated blocking intervals are replaced by products of averaged cavity probabilities, including when both intervals involve the same neighbour. This approximation neglects correlations due to differences between sites. With the counting used in Eq.~\eqref{eq:I2}, it gives the normalized two-switch coefficient $z-2$. The correction amplitudes below are computed within this approximation, while the critical line and leading exponent are unaffected by it.

Using the decomposition in Eq.~\eqref{eq:hierarCav} and the definitions in Eqs.~\eqref{eq:defI1} and~\eqref{eq:defI2}, the resulting approximate cavity equation at $p=p_c$, retaining terms through order $t^{-3a}$, is
\begin{equation}
\label{eq:equaCorrCavMixedGeneric}
\begin{split}
0=&\frac{1-2c}{2c}\,\hat\phi^2(t)
+\frac{(z-3)(3c-2)}{6c}\,\hat\phi^3(t)\\
&+\left[1+\frac{(z-3)(1-2c)}{c}\,\hat\phi(t)\right]I^{(1)}(t)\\
&+(z-2)I^{(2)}(t)-(z-3)K(t).
\end{split}
\end{equation}
For $c=1$, Eq.~\eqref{eq:equaCorrCavMixedGeneric} reproduces the fixed-facilitation result of Sec.~\ref{sec:fixed_facilitation}.

We look for an asymptotic solution of the form
\begin{equation}
\label{eq:mixedAnsatzGeneric}
\hat\phi(t)=(t/t_0)^{-a}+\hat\delta(c,z)\,(t/t_0)^{-2a}+O(t^{-3a}).
\end{equation}
Substituting Eq.~\eqref{eq:mixedAnsatzGeneric} into Eq.~\eqref{eq:equaCorrCavMixedGeneric}, and using
\begin{equation}
    I^{(1)}(t)\simeq I_{12}(c)(t/t_0)^{-2a}+I_{13}(c)\hat\delta(c,z)(t/t_0)^{-3a},
\end{equation}
\begin{equation}
I^{(2)}(t)\simeq I_{23}(c)(t/t_0)^{-3a},
\end{equation}
we first recover the leading equation for the exponent,
\begin{equation}
\label{eq:aMixedGeneric}
\frac{\Gamma^2(1-a)}{\Gamma(1-2a)}=\frac{1}{2c}.
\end{equation}
The coefficients $I_{12}(c)$, $I_{13}(c)$ and $I_{23}(c)$ are defined as in Eqs.~\eqref{eq:defI12}, \eqref{eq:defI13} and \eqref{eq:defI23}, with $a$ determined by Eq.~\eqref{eq:aMixedGeneric}. Notice that $I_{12}(c)=1-1/(2c)$ on the critical line.

Collecting terms of order $t^{-3a}$ gives the factorization estimate of the correction to the cavity persistence:
\begin{equation}
\label{eq:deltaHatMixedGeneric}
\hat\delta(c,z)=
\frac{\begin{aligned}
       &(z-3)\bigl[3c^2\bigl(I_{13}(c)-1\bigr)-4c+3\bigr]\\[-2pt]
       &\quad-6c^2(z-2)I_{23}(c)
      \end{aligned}}
     {6c\bigl[1+c\bigl(I_{13}(c)-2\bigr)\bigr]}.
\end{equation}
For $c=1$ this expression reduces to Eq.~\eqref{eq:correctCoeffCavity}, as it should. The denominator vanishes as $c\to1/2^+$. For $z\geq4$ the numerator has a nonzero limit, giving the divergence at the tricritical point.

Let us now compute the physical site persistence. The bulk zero-switch functional is
\begin{equation}
\label{eq:defTmixSite}
T_{\rm site}(P;c,z)=c\,F(P,z,2)+(1-c)\,F(P,z,3),
\end{equation}
so that
\begin{equation}
\label{eq:siteZeroSwitchMixedGeneric}
\phi_b^{(0)}(t)=p\,T_{\rm site}(\hat\phi(t);c,z).
\end{equation}
Expanding at the critical point gives
\begin{equation}
\label{eq:siteZeroExpansionMixed}
\phi_b^{(0)}(t)=
\frac{z}{2}\hat\phi^2(t)
+\frac{z(z-2)(1-3c)}{6c}\hat\phi^3(t)
+O(\hat\phi^4).
\end{equation}
The one-switch contribution to the site persistence contributes, at the order needed here,
\begin{equation}
\label{eq:siteOneSwitchMixedGeneric}
\phi_b^{(1)}(t)=z(z-2)\hat\phi(t)I^{(1)}(t)+O(t^{-4a}).
\end{equation}
Within the same factorization approximation, the two-term prediction for the site persistence is
\begin{equation}
\label{eq:sitePersistenceMixedGeneric}
\phi(t)\simeq\frac{z}{2}(t/t_0)^{-2a}+\delta(c,z)(t/t_0)^{-3a},
\end{equation}
with
\begin{equation}
\label{eq:deltaSiteMixedGeneric}
\delta(c,z)=
z\,\hat\delta(c,z)
+z(z-2)I_{12}(c)
+\frac{z(z-2)(1-3c)}{6c}.
\end{equation}
For $z=4$ this becomes
\begin{equation}
\delta(c,4)=4\hat\delta(c,4)+8I_{12}(c)+4\left(\frac{1}{3c}-1\right),
\end{equation}
which is the expression used in the numerical comparison below. Within this approximation, the correction coefficient diverges close to the tricritical point as
\begin{equation}
\label{eq:deltaMixedDivergence}
\delta(c,z)\sim \frac{z(z-3)}{24(c-1/2)},
\qquad c\to\tfrac12^+,\quad z\geq4.
\end{equation}
This shows that the subleading correction becomes singular precisely where the power-law critical relaxation crosses over to logarithmic decay.

\begin{figure}[t]
\centering
\includegraphics[width=\columnwidth]{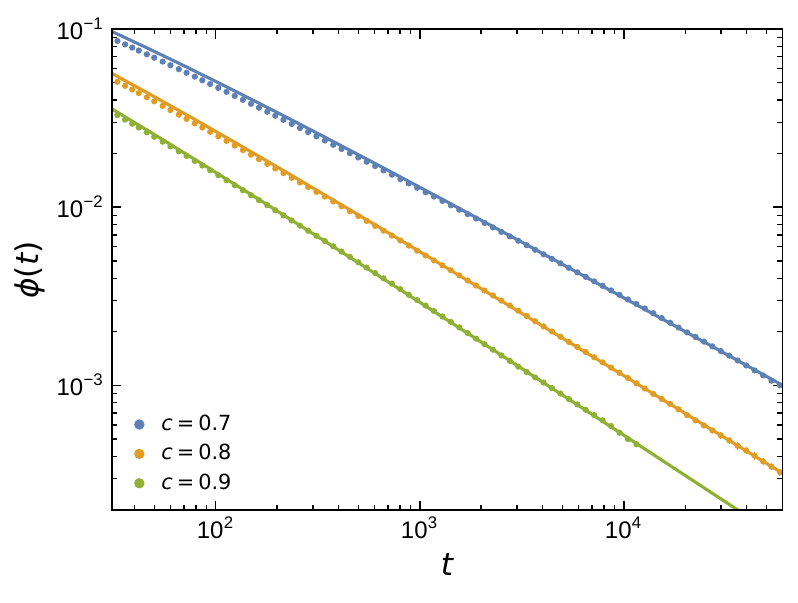}
\caption{Site persistence of the mixed $f_1=3,f_2=2$ model with $z=4$ and $c=0.7,0.8,0.9$. Points are simulations with $N=16\times10^6$, averaged over six runs for each model. Error bars indicate the standard error of the mean and are smaller than the symbols where not visible. Solid curves include the first correction computed within the averaged factorization approximation, using Eqs.~\eqref{eq:deltaHatMixedGeneric} and~\eqref{eq:deltaSiteMixedGeneric}. The time scale $t_0$ is fitted to the two-term expression for $t\geq3\times10^3$.}
\label{fig:phi-mixed}
\end{figure}

In Fig.~\ref{fig:phi-mixed}, we compare the factorized two-term prediction with numerical simulations for $z=4$ and $c=0.7,0.8,0.9$. For each $c$, we determine the single parameter $t_0$ by an unweighted least-squares fit of $\ln\phi(t)$ to Eq.~\eqref{eq:sitePersistenceMixedGeneric} for $t\geq3\times10^3$. This gives $t_0=0.449,\ 0.285,\ 0.193$, respectively.

\section{Tricritical point and logarithmic corrections}
\label{sec:tricritical}

In this section we study the behavior of higher order corrections at the tricritical point. As discussed in Sec.~\ref{sec:mixed}, for mixed-facilitation models there is a point at which the relaxation dynamics becomes of the $A_3$ type, yielding a logarithmic behavior $\phi(t)\sim 1/\ln^4 t$~\cite{gotze1989logarithmic,FAdyn}.

We use the same averaged factorization approximation as in Sec.~\ref{sec:mixed}. In the logarithmic regime, however, the power counting differs from the power-law one, because $\hat\phi(t)$ decays only as $1/\ln^2 t$. In Eq.~\eqref{eq:equaCorrCavMixedGeneric} the prefactors of $I^{(1)}$ and $I^{(2)}$ were expanded only to the order needed for the $t^{-3a}$ correction, and terms such as $\hat\phi^2 I^{(1)}$ or $\hat\phi\,I^{(2)}$ were neglected as being of higher order in $t^{-a}$. Here these terms are suppressed only by powers of $1/\ln t$, so the prefactors have to be considered in full. For $z=4$, the counting of Eqs.~\eqref{eq:I1} and~\eqref{eq:I2}, extended to the mixed model, gives the one- and two-switch cavity contributions
\begin{align}
\hat\phi_b^{(1)}(t)&=6\,p\,\big[c+(1-2c)\,\hat\phi(t)\big]\,I^{(1)}(t)-6\,p\,c\,K(t),
\label{eq:I1tri}\\
\hat\phi_b^{(2)}(t)&\simeq 6\,p\,\big[2c+(1-2c)\,\hat\phi(t)\big]\,I^{(2)}(t).
\label{eq:I2tri}
\end{align}
The terms proportional to $c$ come from the sites with facilitation $f_1=3$, while those proportional to $1-c$ come from the $f_2=2$ histories in which one additional free neighbour stays down throughout $[0,t]$. At $c=1/2$ the dependence on $\hat\phi$ cancels exactly in both prefactors. Moreover, at $c=1/2$ and $p=p_c=2/3$ the zero-switch functional in Eq.~\eqref{eq:defTmixCavity} gives exactly $p\,T_{\rm cav}(\hat\phi)=\hat\phi-\hat\phi^3/3$. Dividing by the coefficient of $I^{(1)}$, Eq.~\eqref{eq:equaCorrCavMixedGeneric} is replaced by
\begin{equation}
    \label{eq:A3}
    0=-\frac{1}{6}\hat\phi^3(t)+I^{(1)}(t)+2I^{(2)}(t)-K(t).
\end{equation}
Within the averaged factorization approximation, Eq.~\eqref{eq:A3} retains the terms needed through order $[\ln(t/t_0)]^{-11}$.

In order to solve Eq.~\eqref{eq:A3} we consider $\hat{\phi}(t)=g(\ln t)$. Using this ansatz we can rewrite the integrals $I^{(1)}$ and $I^{(2)}$ as follows:
\begin{equation}
\label{eq:defI1log}
    I^{(1)}(t)=\int_0^t dt'\left(-\frac{dg(\ln t')}{dt'}\right)\big(g(\ln(t-t'))-g(\ln t)\big),
\end{equation}
\begin{multline}
\label{eq:defI2log}
I^{(2)}(t)=\int_0^t dt_1 \int_{t_1}^{t} dt_2 
\left(-\frac{d\, g(\ln t_1)}{dt_1}\right)
\frac{d\, g(\ln(t-t_2))}{dt_2}\\
\times \Big(
g(\ln(t_2-t_1))
- g(\ln t_2)
- g(\ln(t-t_1))
+ g(\ln t)
\Big).
\end{multline}
The one-switch integral can be expanded by substituting $y=\ln t$ and $x=t'/t$:
\begin{equation}
\label{eq:I1ylog}
    I^{(1)}(y)=-\int_{0}^{1} dx\, \frac{d g(y+\ln x)}{dx}\big(g(y+\ln(1-x))-g(y)\big).
\end{equation}
For large $y$ we expand the two factors as
\begin{equation}
        \frac{d\, g(y+\ln x)}{dx} = \frac{1}{x}\Big(g'(y)+g''(y)\ln x+g^{(3)}(y)\frac{\ln^2 x}{2}+\dots \Big),
\end{equation}
\begin{equation}
\begin{aligned}
&g(y+\ln(1-x))-g(y)\\
&\quad=g'(y)\ln(1-x)+g''(y)\frac{\ln^2(1-x)}{2}\\
&\qquad+g^{(3)}(y)\frac{\ln^3(1-x)}{6}+\dots
\end{aligned}
\end{equation}
This allows us to extract the dependence on $y$ from the integral in terms of $g^{(n)}(y)\,g^{(m)}(y)$, weighted by the coefficients $G_{n,m}$ obtained by integrating over $x$:
\begin{equation}
\label{eq:defGnm}
G_{n,m} = \int_0^1 \frac{dx}{x}\, \frac{\ln^{\,n-1} x}{(n-1)!}\, \frac{\ln^{\,m}(1-x)}{m!},
\end{equation}
so that the one-switch term becomes
\begin{equation}
\label{eq:I1logG}
I^{(1)}(y) = - \sum_{n,m \geq 1} g^{(n)}(y)\, g^{(m)}(y)\, G_{n,m}.
\end{equation}
The two-switch integral $I^{(2)}$ can be treated in a similar fashion by introducing the dimensionless variables
\begin{equation}
x_1 = \frac{t_1}{t}, \qquad x_2 = \frac{t_2}{t},
\end{equation}
with $0 < x_1 < x_2 < 1$. In terms of these variables the integral can be rewritten as
\begin{equation}
\label{eq:I2ylog}
\begin{aligned}
I^{(2)}(y) &= \int_0^1 dx_1 \int_{x_1}^1 dx_2 \;
\left(-\frac{d\, g(y+\ln x_1)}{dx_1}\right)\\
&\times \frac{d\, g(y+\ln(1-x_2))}{dx_2}\\
&\times \Big(
g(y+\ln(x_2-x_1))
- g(y+\ln x_2)\\
&\qquad - g(y+\ln(1-x_1))
+ g(y)
\Big).
\end{aligned}
\end{equation}
We now expand all terms around $y$:
\begin{equation}
\frac{d\, g(y+\ln x_1)}{dx_1}
= \frac{1}{x_1} \sum_{n\ge1} g^{(n)}(y)\frac{\ln^{n-1} x_1}{(n-1)!},
\end{equation}
\begin{multline}
\frac{d\,g(y+\ln(1-x_2))}{dx_2}
=\\
-\frac{1}{1-x_2}\sum_{m\ge1}
g^{(m)}(y)\frac{\ln^{m-1}(1-x_2)}{(m-1)!},
\end{multline}
\begin{equation}
\begin{aligned}
&g(y+\ln(x_2-x_1)) - g(y+\ln x_2) \\
&\quad - g(y+\ln(1-x_1)) + g(y) \\
&= \sum_{k\ge1} g^{(k)}(y)\Big[
\frac{\ln^k(x_2-x_1)}{k!}
- \frac{\ln^k x_2}{k!}
- \frac{\ln^k(1-x_1)}{k!}
\Big].
\end{aligned}
\end{equation}
Collecting all contributions, the two-switch term can be written in factorized form as
\begin{equation}
\label{eq:I2logFactorized}
I^{(2)}(y) =
\sum_{n,m,k \geq 1}
g^{(n)}(y)\, g^{(m)}(y)\, g^{(k)}(y)\,
H_{n,m,k},
\end{equation}
where the two derivative minus signs in Eq.~\eqref{eq:defI2log} cancel. The coefficients $H_{n,m,k}$ are given by
\begin{equation}
\label{eq:defHnmk}
\begin{aligned}
H_{n,m,k} &= \int_0^1 dx_1 \int_{x_1}^1 dx_2 \;
\frac{1}{x_1(1-x_2)} \\
&\times \frac{\ln^{n-1} x_1}{(n-1)!}
\frac{\ln^{m-1}(1-x_2)}{(m-1)!} \\
&\times \Big[
\frac{\ln^k(x_2-x_1)}{k!}
- \frac{\ln^k x_2}{k!}
- \frac{\ln^k(1-x_1)}{k!}
\Big].
\end{aligned}
\end{equation}
To expand $K(t)$, we square the Taylor series for $g(y+\ln(1-x))-g(y)$. The product of the terms of orders $m$ and $k$ contains $\ln^{m+k}(1-x)/(m!k!)$, so integration over $x$ gives $\binom{m+k}{m}G_{n,m+k}$. Substituting these expansions and multiplying by $-1$, Eq.~\eqref{eq:A3} becomes
\begin{equation}
\label{eq:A3gform}
\begin{aligned}
0={}&\mu\,g^3(y)
+\sum_{n,m\geq1}G_{n,m}\,g^{(n)}(y)g^{(m)}(y)
\\
&-\sum_{n,m,k\geq1}\left[2H_{n,m,k}+\binom{m+k}{m}G_{n,m+k}\right]\\
&\qquad{}\times g^{(n)}(y)g^{(m)}(y)g^{(k)}(y),
\end{aligned}
\end{equation}
with $\mu=1/6$. The coefficients $G_{n,m}$ and $H_{n,m,k}$ needed below can be evaluated in closed form in terms of Riemann zeta values; they are reported in Appendix~\ref{app:coefficients}.

To fix the order at which the expansion is truncated, we count the powers of $y=\ln t$ carried by successive switch contributions. Since the cavity persistence decays as $g(y)\simeq\tilde c_{2,0}/y^2$, each $y$-derivative lowers the order by one power, $g^{(j)}(y)\sim y^{-(2+j)}$, so that $g'(y)\sim y^{-3}$. The surviving zero-switch nonlinearity is cubic, $g^3\sim y^{-6}$, and the leading one-switch term $I^{(1)}\sim (g')^2\sim y^{-6}$ balances it, fixing $\tilde c_{2,0}$ and reproducing the $A_3$ logarithmic law. The one-switch correction $K(t)$ and the two-switch term $I^{(2)}(t)$ both scale as $(g')^3$ and therefore enter at order $y^{-9}$, three powers of $1/y$ below the leading $y^{-6}$ balance. More generally, an $n$-switch contribution first appears at order $y^{-3(n+1)}$, so that in the logarithmic regime each additional switch costs three powers of $1/\ln t$, in contrast with the single factor $t^{-a}$ of the power-law regime. The three-switch term, which we do not compute, would therefore first contribute at order $y^{-12}$. Within this factorized approximation, retaining the hierarchy up to $I^{(2)}$ gives the asymptotic equation through order $y^{-11}$, which determines the coefficients of $g(y)$ up to and including $1/y^7$; the first coefficient that would require the three-switch contribution is the one at order $1/y^8$, where we truncate. Retaining $I^{(2)}$ thus extends the computed expansion by three orders in $1/\ln t$ relative to the one-switch theory, which is complete only through $y^{-8}$, i.e.\ $g$ up to $1/y^4$.

We solve Eq.~\eqref{eq:A3gform} by adopting the asymptotic ansatz
\begin{equation}
\label{eq:ansatzG}
g(y) = \sum_{n=2}^{\infty} \frac{1}{y^n}
\sum_{k=0}^{n-2} \tilde{c}_{n,k}\, (\ln y)^k,
\end{equation}
valid in the limit $y \to \infty$. The solution is then obtained by requiring that the equation is satisfied order by order in $1/y$ and in $\ln y$, which determines the coefficients $\tilde{c}_{n,k}$ recursively. The recursion leaves $\tilde c_{3,0}$ undetermined. We absorb this constant into the time scale $t_0$ by writing $y=\ln(t/t_0)$ and setting $\tilde c_{3,0}=0$. At the two lowest orders we find $\tilde c_{2,0}=4\pi^2$ and $\tilde c_{3,1}=144\,\zeta(3)$, i.e.\
\begin{equation}
\label{eq:gleading}
g(y)\simeq\frac{4\pi^2}{y^2}\left[1+\frac{36\,\zeta(3)}{\pi^2}\,\frac{\ln y}{y}+O\!\left(\frac{\ln^2y}{y^2}\right)\right],
\end{equation}
which has the structure of the $A_3$ decay law~\cite{gotze1989logarithmic,gotze2004critical}. The values of all the computed coefficients are reported in Appendix~\ref{app:coefficients}.

Following the same steps as in Sec.~\ref{subsec:site_persistence_correction}, we compute the site persistence from the mixed-facilitation zero- and one-switch contributions in Eqs.~\eqref{eq:siteZeroSwitchMixedGeneric} and~\eqref{eq:siteOneSwitchMixedGeneric}. At the tricritical point, $c=1/2$ and $p=p_c$, with $p_c$ given by Eq.~\eqref{eq:pcMixedGeneric}, the zero-switch term is exactly $p\,T_{\rm site}(\hat\phi)=2\hat\phi^2-\frac{4}{3}\hat\phi^3$, and the site persistence admits the expansion
\begin{equation}
\label{eq:sitelogseries}
    \phi(y)=\sum_{n=4}^{\infty}\sum_{k=0}^{n-4}
    c_{n,k}\,\frac{(\ln y)^k}{y^n},
\end{equation}
with $c_{4,0}=32\pi^4$ and $c_{5,1}=2304\,\pi^2\zeta(3)$. Within the same approximation, the power counting fixes where the one-switch site theory stops. The site persistence starts at $\phi\sim \frac{z}{2}g^2\sim y^{-4}$, and its reliability is set by the weaker of two constraints. On one hand, the leading term $\frac{z}{2}g^2$ inherits the accuracy of the cavity solution inserted into it: with the one-switch cavity theory $g(y)$ is controlled through $1/y^4$, so that $\phi$ is clean through $1/y^6$, the first contaminated coefficients arising from the cross term with the undetermined $\tilde c_{5,k}$. On the other hand, the site contributions omitted by truncating at one switch are far subleading: the site two-switch term scales as $\phi_b^{(2)}\sim g\,I^{(2)}\sim y^{-11}$, and the $\hat\phi^2 I^{(1)}\sim y^{-10}$ correction to the prefactor of Eq.~\eqref{eq:siteOneSwitchMixedGeneric} is also beyond the orders considered here. The binding constraint is therefore the cavity input, not the omitted site switch, and the one-switch site theory is complete through $1/y^6$. Including $I^{(2)}$ in the cavity extends $g$ to $1/y^7$ and thus $\phi$ to $1/y^9$.

\begin{figure}
\centering
\includegraphics[width=\columnwidth]{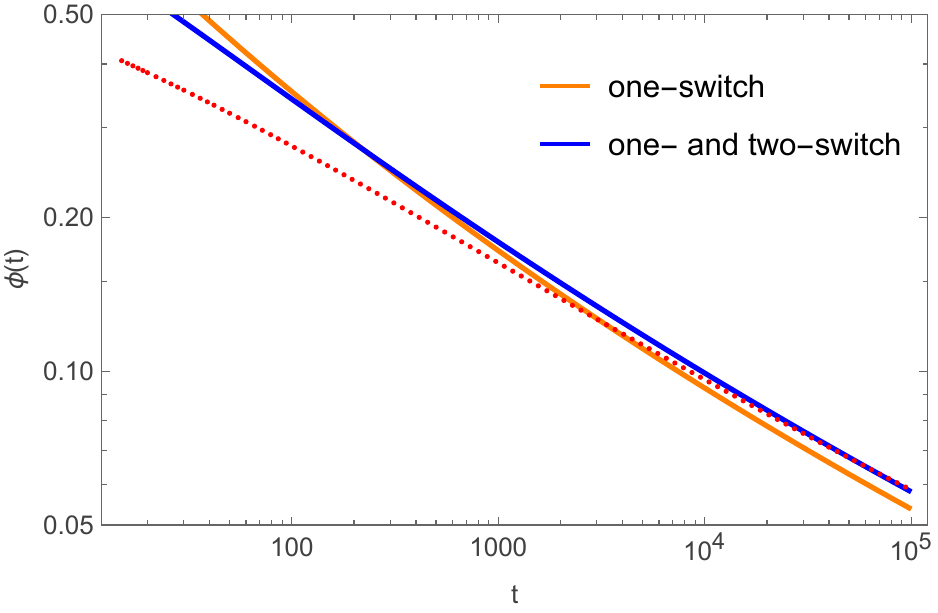}
\caption{Persistence function $\phi(t)$ at the tricritical point of the mixed-facilitation model on a Bethe lattice ($z=4$, $c=1/2$, $p=p_c=2/3$). Points are numerical simulations. The orange line is the one-switch prediction, Eq.~\eqref{eq:sitelogseries} truncated at order $1/y^6$; the blue line also includes the two-switch term and is truncated at order $1/y^9$. The time scale $t_0$ is the only free parameter, fitted for the two-switch curve on the last ten data points ($4\times10^4\lesssim t\leq9.4\times10^4$), which gives $t_0=1.09\times10^{-4}$.}
\label{fig:A3dyn}
\end{figure}

The results are compared with numerical data in Fig.~\ref{fig:A3dyn}, where we contrast the one-switch prediction, Eq.~\eqref{eq:sitelogseries} truncated at $1/y^6$, with the prediction including the two-switch term, truncated at $1/y^9$. We fit the time scale $t_0$ to the last ten data points using the prediction that includes the two-switch term, and use the same value for both curves. The inclusion of the two-switch term leads to a significant improvement of the agreement with the numerical data.

\section{Effective exponent analysis}
\label{sec:aeff}

The comparison of Fig.~\ref{fig:A3dyn} requires fitting the microscopic time scale $t_0$. In the logarithmic regime this is a delicate point: a change of $t_0$ shifts $y=\ln(t/t_0)$ by a constant, and this shift mixes the different orders of the expansion~\eqref{eq:ansatzG}. In analogy with the parametric test of Fig.~\ref{fig:parametric_exponent_z3} for the power-law case, we therefore consider a representation that does not depend on $t_0$, namely the effective exponent
\begin{equation}
\label{eq:aeffdef}
a_{\rm eff}(t)\equiv-\frac{d\ln\phi(t)}{d\ln t},
\end{equation}
regarded as a function of $\phi(t)$. In the power-law regime $a_{\rm eff}$ tends to $2a$, while at the tricritical point it vanishes logarithmically.

The natural tool for this representation is the structure of Eq.~\eqref{eq:A3gform}, which does not contain $y$ explicitly. Its asymptotic solution can therefore be described by expressing the derivative of $g$ as a function of $g$ itself,
\begin{equation}
\label{eq:hdef}
g'(y)=g(y)\,h\big(g(y)\big),
\end{equation}
so that all higher derivatives follow from the chain rule, $g''=g\,h\,(h+g\,h')$, and so on. Substituting these relations into Eq.~\eqref{eq:A3gform} gives an equation for the function $h(g)$. At leading order, $g\simeq4\pi^2/y^2$ gives $h\simeq-2/y=-\sqrt{g}/\pi$, which suggests the expansion
\begin{equation}
\label{eq:hexp}
h(g)=\sum_{i\geq1}h_i\,g^{i/2}.
\end{equation}
Inserting Eq.~\eqref{eq:hexp} into Eq.~\eqref{eq:A3gform} and collecting powers of $\sqrt g$, the order $g^{(5+i)/2}$ fixes the coefficient $h_i$. Since $\sqrt g\sim1/y$, the order $g^{11/2}$ corresponds to $y^{-11}$, so that the equation determines $h_1,\dots,h_6$. The first three coefficients involve only the one-switch contribution,
\begin{equation}
\label{eq:h123}
\begin{aligned}
h_1&=-\frac{1}{\pi},\qquad h_2=\frac{9\,\zeta(3)}{\pi^4},\\
h_3&=\frac{7\pi^6-7344\,\zeta^2(3)}{32\,\pi^7},
\end{aligned}
\end{equation}
while $h_4$, $h_5$ and $h_6$ also depend on the two-switch term; their expressions are given in Appendix~\ref{app:coefficients}.

Within the same approximation, the site persistence is a function of $g$ only. Using $\phi=p\,T_{\rm site}(g)+z(z-2)\,g\,I^{(1)}$ and expressing $I^{(1)}$ through Eq.~\eqref{eq:hdef}, we find
\begin{equation}
\label{eq:phig}
\phi(g)=2g^2-\frac{4}{3}g^3+\frac{4}{3}g^4+O(g^5),
\end{equation}
where the term of order $g^{9/2}$ vanishes, and the last term is the one-switch site contribution. The effective exponent is then a function of $g$ only,
\begin{equation}
\label{eq:aeffg}
a_{\rm eff}=-h(g)\,\frac{g\,\phi'(g)}{\phi(g)}
=\frac{2}{\pi}\sqrt g-\frac{18\,\zeta(3)}{\pi^4}\,g+O\big(g^{3/2}\big),
\end{equation}
where we used $g\phi'/\phi=2-\frac{2}{3}g+O(g^2)$ from Eq.~\eqref{eq:phig}. To express $a_{\rm eff}$ as a function of the measured quantity $\phi$, we invert Eq.~\eqref{eq:phig}. Since $\phi\simeq2g^2$, the natural variable is $\phi^{1/4}\propto\sqrt g$, and one finds
\begin{equation}
\label{eq:ginv}
\sqrt g=\left(\frac{\phi}{2}\right)^{1/4}\left[1+\frac{\sqrt\phi}{6\sqrt2}+O(\phi)\right].
\end{equation}
Substituting Eq.~\eqref{eq:ginv} into Eq.~\eqref{eq:aeffg} gives an expansion in powers of $\phi^{1/4}$,
\begin{equation}
\label{eq:aeffexp}
a_{\rm eff}=\sum_{k\geq1}a_k\,\phi^{k/4},
\end{equation}
whose first coefficients are
\begin{equation}
\label{eq:a123}
\begin{aligned}
a_1&=\frac{2^{3/4}}{\pi},\qquad a_2=-\frac{9\sqrt2\,\zeta(3)}{\pi^4},\\
a_3&=\frac{2^{1/4}\left(22032\,\zeta^2(3)-37\pi^6\right)}{96\,\pi^7}.
\end{aligned}
\end{equation}
The coefficient $a_1$ comes from the leading term of Eq.~\eqref{eq:aeffg}, $a_2$ from the term linear in $g$, while from $a_3$ on also the higher coefficients $h_i$ and the corrections in Eq.~\eqref{eq:ginv} contribute. Since $\phi^{1/4}\propto1/\ln t$ at leading order, the leading term $a_{\rm eff}\simeq(2^{3/4}/\pi)\,\phi^{1/4}$, equivalently $a_{\rm eff}\simeq4/\ln(t/t_0)$, is a straight line through the origin in the $(\phi^{1/4},a_{\rm eff})$ plane, in analogy with the first-order prediction of Eq.~\eqref{eq:parametric_persistence_correction}, which is linear in $\sqrt\phi$ for the power-law case.

The coefficients $a_1$, $a_2$ and $a_3$ depend only on $h_1$, $h_2$, $h_3$ and on the zero-switch part of $\phi(g)$, and are therefore fixed by the one-switch theory. The two-switch contribution first enters $a_4$ through $h_4$ (in fact $a_4=-h_4$), while the one-switch site term $\frac{4}{3}g^4$ first enters $a_5$. With $h$ known up to $h_6$ and $\phi(g)$ through $g^{9/2}$, the expansion~\eqref{eq:aeffexp} is controlled through $\phi^{3/2}$: the term $\phi^{7/4}$ would require $h_7$, i.e.\ the three-switch contribution, together with the $O(g^5)$ term of Eq.~\eqref{eq:phig}. The one-switch theory controls $a_{\rm eff}$ through $\phi^{3/4}$. The values of $a_4$, $a_5$ and $a_6$ are reported in Appendix~\ref{app:coefficients}.

In Fig.~\ref{fig:aeff} we compare these predictions with the effective exponent measured in the simulations of Fig.~\ref{fig:A3dyn}. The data lie at $\phi^{1/4}\gtrsim0.5$, far from the asymptotic regime. At the latest accessible times the leading term overestimates the measured exponent, which shows how large the logarithmic corrections are in this regime. Including the two-switch term reduces the discrepancy at all nine data points in this parameter-free comparison.

\begin{figure}
\centering
\includegraphics[width=\columnwidth]{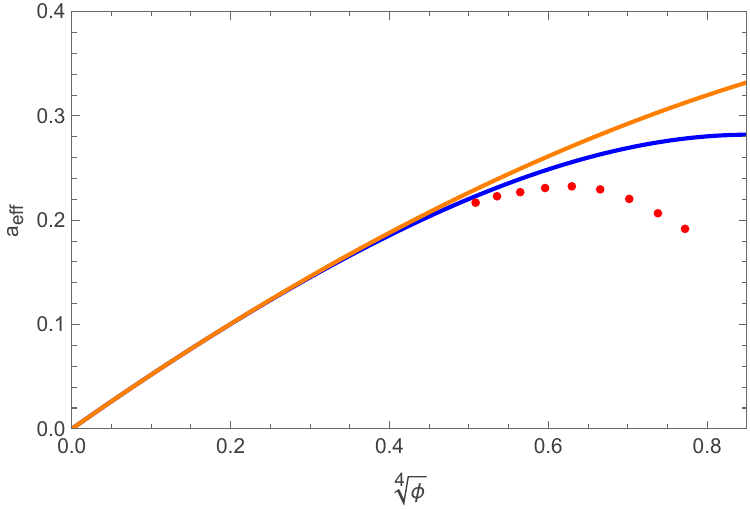}
\caption{Effective exponent $a_{\rm eff}=-d\ln\phi/d\ln t$ at the tricritical point ($z=4$, $c=1/2$, $p=p_c=2/3$), as a function of $\phi^{1/4}$. Points are obtained from the data of Fig.~\ref{fig:A3dyn}. For each point, we estimate $a_{\rm eff}$ as $-\Delta\ln\phi/\Delta\ln t$ over ten consecutive observation intervals and plot it at the value of $\phi^{1/4}$ at the later endpoint. The orange line is the one-switch prediction, Eq.~\eqref{eq:aeffexp} truncated at $\phi^{3/4}$; the blue line also includes the two-switch term and is truncated at $\phi^{3/2}$. No parameter is fitted.}
\label{fig:aeff}
\end{figure}

\section{Discontinuous transitions}
\label{sec:discontinuous}
Let us now discuss the case of discontinuous transitions. Again, the condition that $\phi_b^{(2)}=O(t^{-3 \, a})$ as suggested by the decay of the combined contribution from histories with two or more switches in Fig.~1 of Ref.~\cite{FAdyn} is consistent with the assumption that a spin that unblocks at time $t_1$ thermalizes rapidly so that the probability that it is blocked again between $t_2$ and $t$ gives an additional $O(t^{-a})$ factor. However, a quantitative computation is made more difficult due to the presence of frozen clusters of spins that act as a source of quenched disorder. At site $i$, the local persistence probability $\langle\phi_i(t)\rangle_{\rm th}$ is the average of the indicator defined in Sec.~\ref{sec:model} over thermal histories at fixed frozen environment. Diagrams with at most one continuous segment on each leg can be written in terms of the site average of this probability. For two separated segments on the same leg, factorization at fixed environment gives the site average of the product,
\begin{equation}
\frac{1}{N}\sum_{i=1}^{N}
\langle\phi_i(t_1)\rangle_{\rm th}\,
\langle\phi_i(t-t_2)\rangle_{\rm th}.
\end{equation}
This quantity depends on how the two local probabilities vary together across sites. Maybe the problem could be solved by combining the dynamical method used here with those of~\cite{perrupato2023thermodynamics} but we have not investigated further this possibility. For fixed-facilitation continuous models, this source of heterogeneity is absent at leading order because all cavity sites have the same local constraint. The treatment of mixed-facilitation continuous models in Sec.~\ref{sec:mixed} uses an averaged factorization approximation at the level of the two-switch contribution.

\section{Conclusions}  
\label{sec:conclusions}

In this work we have computed the first subleading correction to the critical dynamics of Fredrickson-Andersen kinetically constrained models on the Bethe lattice, going beyond the asymptotic theory of Ref.~\cite{FAdyn}, which is equivalent to critical Mode-Coupling Theory. For fixed-facilitation models with a continuous transition ($f=z-1$), we obtained analytically both the leading amplitude and the first subleading amplitude, $\phi(t)=A\,(t/t_0)^{-2a}+B\,(t/t_0)^{-3a}$, so that the microscopic time scale $t_0$ is the only parameter left to be fixed when comparing with simulations. For mixed-facilitation models, we estimated the correction along the continuous critical line using an averaged factorization approximation. For $z\geq4$, the correction amplitude diverges as $c\to 1/2^+$, signalling the crossover from power-law to logarithmic relaxation. At the tricritical point we constructed an asymptotic expansion in $\ln t$, in which the two-switch contribution extends the computed expansion by three orders in $1/\ln t$ with respect to the one-switch theory.

The method developed in Refs.~\cite{FAdyn,KAdyn} rests on the hierarchy of the $n$-switch persistences $\phi_b^{(n)}(t)$, ordered in powers of $t^{-a}$. To compute the leading order one neglects the $n$-switch persistences with $n \geq 2$, the present computation confirms that the contribution of the two-switch diagrams is indeed subleading, thus adding consistency to the whole theory. The two additional contributions are shown diagrammatically in Eq.~\eqref{eq:phi2graph}. Two-switch diagrams with at most one continuous segment on each leg can be written exactly in terms of the cavity persistence $\hat\phi(t)$ and contribute at order $t^{-3a}$. Diagrams with two continuous segments on the same leg require the local re-equilibration assumption, which provides the additional factor $t^{-a}$ needed to respect the hierarchy. Figure~\ref{eq:1and2switch} measures the one- and two-switch contributions to the site persistence and thus provides an indirect check of the cavity calculation.

Since we are dealing with critical phenomena, where convergence to the asymptotic behaviour is slow, these corrections are important for a reliable comparison with numerical data. At accessible times, the leading power law alone can lead to biased estimates or misleading interpretations of the simulations. Including the first correction markedly improves the agreement with numerics, also in representations that do not depend on $t_0$ (Figs.~\ref{fig:parametric_exponent_z3} and ~\ref{fig:aeff}), both in the power-law and in the logarithmic regime. A larger $t_0$ brings the one-switch prediction in Fig.~\ref{fig:A3dyn} closer to the late-time persistence data. In the parameter-free comparison of Fig.~\ref{fig:aeff}, the one-switch prediction overestimates the effective exponent at all nine data points.

At a continuous transition with fixed facilitation, all cavity sites are statistically equivalent, and we use the local re-equilibration assumption to factorize the contribution of two separated blocking intervals on the same branch. For discontinuous transitions, frozen clusters act as a source of quenched
disorder. Even if the probabilities for two separated intervals on the same branch factorize at fixed frozen environment, their product must still be averaged over sites and cannot be determined from the average persistence alone (Sec.~\ref{sec:discontinuous}). A natural next step is to generalize the method to continuous transitions in the presence of quenched disorder, for instance to mixed-facilitation models without the averaged factorization approximation. If the heterogeneity between sites can be handled in that setting, the same scheme might then be extended to discontinuous transitions, possibly by combining the dynamical approach used here with the static cavity methods of Ref.~\cite{perrupato2023thermodynamics}.

\begin{acknowledgments}
We acknowledge the financial support of the Simons Foundation (Grant No. 454949, Giorgio Parisi). 
\end{acknowledgments}

\appendix 

\section{Analytic evaluation of the integral $I_{23}$}
\label{app:I23}

In this appendix we compute analytically the integral
\begin{multline}
\label{eq:defI23_app}
I_{23}=\int_0^1 ds_1\int_{s_1}^1 ds_2\,
\frac{a}{s_1^{a+1}}\frac{a}{(1-s_2)^{a+1}}\\ \times
\left[
\frac{1}{(s_2-s_1)^a}+1-\frac{1}{(1-s_1)^a}-\frac{1}{s_2^a}
\right].
\end{multline}
The potentially singular region corresponds to $s_1\to0$ and $s_2\to s_1$.  
Setting $s_1=x$ and $s_2=x+y$ with $x,y\ll1$, one finds that the integrand 
behaves as $x^{-a-1}(y^{-a}-(x+y)^{-a})$, and the integration measure gives 
$\int dx\,dy \sim \int dr\, r^{-2a}$, which is convergent only for $a<1/2$. 
Hence the integral is well defined for
\begin{equation}
0<a<\frac12 .
\end{equation}
Introducing
\begin{equation}
u=s_1, \qquad v=1-s_2 ,
\end{equation}
the integration domain becomes the simplex
\begin{equation}
u>0,\qquad v>0,\qquad u+v<1,
\end{equation}
and the integral can be rewritten as
\begin{multline}
\label{eq:I23_uv}
I_{23}
=
a^2
\int_0^1
du\int_0^1 dv\,\,\Theta(1-u-v)\,
u^{-a-1}v^{-a-1}\\ \times 
\Big[
\frac{1}{(1-u-v)^{a}}+1-\frac{1}{(1-u)^{a}}-\frac{1}{(1-v)^{a}}
\Big],
\end{multline}
where $\Theta(\bullet)$ is the Heaviside theta function. The bracket can be expanded as a double power series. The expansion follows from the binomial series
\begin{equation}
(1-x)^{-a}=\sum_{k=0}^{\infty}\frac{(a)_k}{k!}\,x^k ,
\qquad |x|<1 ,
\end{equation}
where $(a)_k$ is the Pochhammer symbol:
\begin{equation}
(x)_n=\frac{\Gamma(x+n)}{\Gamma(x)}=x\,(x+1)\cdots(x+n-1).
\end{equation}
Applying this to each term,
\begin{align}
(1-u-v)^{-a}
&=\sum_{k=0}^{\infty}\frac{(a)_k}{k!}(u+v)^k\\
&=\sum_{k=0}^{\infty}\frac{(a)_k}{k!}
\sum_{m=0}^k \binom{k}{m}u^m v^{k-m}\\
&=\sum_{m,n\ge0}\frac{(a)_{m+n}}{m!\,n!}\,u^m v^n ,
\end{align}
while
\begin{equation}
(1-u)^{-a}=\sum_{m\ge0}\frac{(a)_m}{m!}u^m,
\quad
(1-v)^{-a}=\sum_{n\ge0}\frac{(a)_n}{n!}v^n .
\end{equation}
Combining these expressions, the constant term and all terms with either $m=0$ or $n=0$ cancel, leaving
\begin{multline}
(1-u-v)^{-a}+1-(1-u)^{-a}-(1-v)^{-a}\\
=
\sum_{m,n\ge1}\frac{(a)_{m+n}}{m!\,n!}\,u^m v^n ,
\end{multline}
Inserting this expansion into Eq.~\eqref{eq:I23_uv} allows one to integrate term by term, using the Dirichlet integral over the simplex,
\begin{equation}
\int_{u+v<1} du\,dv\,
u^{m-a-1}v^{n-a-1}
=
\frac{\Gamma(m-a)\Gamma(n-a)}{\Gamma(m+n-2a+1)} .
\end{equation}
This yields a double series that can be resummed by standard hypergeometric identities.

Therefore, for $0<a<1/2$ one obtains the closed form
\begin{equation}
\label{eq:I23_final}
\begin{split}
I_{23}
&=
\frac{\Gamma(1-a)^2}{\Gamma(1-2a)}
+
\frac{\Gamma(1-a)^3}{\Gamma(1-3a)}
-
\frac{2\,\Gamma(1-a)\Gamma(1-2a)}{\Gamma(1-3a)}\\&=\frac{\Gamma(1-a)^3}{\Gamma(1-3a)}-I_{12}+I_{13}-1.
\end{split}
\end{equation}
Equation~\eqref{eq:I23_final} provides the analytic evaluation of the integral in Eq.~\eqref{eq:defI23_app} in the full convergence range $0<a<1/2$.

\section{One- and two-switch contributions to the site persistence}
\label{app:site_switch_count}

In Sec.~\ref{subsec:site_persistence_correction} we retained the leading one-switch term, which contributes to the site persistence at order
$t^{-3a}$, while the two-switch term enters at higher order.
Figure~\ref{eq:1and2switch} measures both contributions separately at finite times, so here we count the histories that require exactly one or exactly two changes of blocking pair.

For $f=z-1$, two down neighbours suffice to block a site. As in the cavity calculation, we hold the central spin down while computing the probabilities for its neighbours and multiply by $p$ for the probability that the central spin is initially down.

\paragraph{One switch.}
Consider first the one-switch history in Fig.~\ref{fig:switch_decomposition}. One neighbour stays down throughout $[0,t]$, while two others exchange the blocking role. There are $z$ choices for the neighbour that stays down. The remaining $z-1$ neighbours must supply exactly one switch, as in Eq.~\eqref{eq:I1}. This gives $z\hat\phi(t)\hat\phi_b^{(1)}(t)$.

Now consider a one-switch history in which no neighbour stays down throughout $[0,t]$. Let $t'$ be the latest time up to which some pair of neighbours has stayed down since $0$. The pair that takes over at $t'$ must consist of two other neighbours. Choose the neighbour that first flips at $t'$ and its partner, in $z(z-1)$ ways. The partner stays down through $t'$ and flips before $t$, with probability $\hat\phi(t')-\hat\phi(t)$. Each of the other $z-2$ neighbours has failed to stay down throughout $[0,t']$. Given this, its probability of staying down from $t'$ to $t$ is $q=[\hat\phi(t-t')-\hat\phi(t)]/[1-\hat\phi(t')]$. At least two must do so. By branch independence, the two cases give
\begin{equation}
\label{eq:I1node}
\begin{aligned}
\phi_b^{(1)}(t)={}&z\hat\phi(t)\hat\phi_b^{(1)}(t)\\
 &+p z(z-1)\int_0^t dt'\,[-\hat\phi'(t')]
       [\hat\phi(t')-\hat\phi(t)]\\
 &\qquad{}\times[1-\hat\phi(t')]^{z-2}F(q,z-2,2).
\end{aligned}
\end{equation}
Using the binomial probability $F$ counts the history once even when several pairs can take over at $t'$.

\paragraph{Two switches.}
Consider a site that remains blocked throughout $[0,t]$. Let $t_1$ be the latest time up to which some pair of neighbours has stayed down since $0$, and $t_2$ the earliest time from which some pair stays down until $t$. If $t_2\leq t_1$, these intervals meet or overlap, and at most one switch is needed. If $t_1<t_2$, exactly two switches are needed if and only if a pair stays down throughout the gap $[t_1,t_2]$. Even if several pairs can cover this gap, the history is counted only once.

At $t_1$, exactly one neighbour besides the one flipping up must have stayed down since $0$. If two others had done so, they could have kept the site blocked beyond $t_1$ without a switch. Likewise, exactly one neighbour besides the one flipping down at $t_2$ stays down from $t_2$ to $t$.

Consider first the case in which the same neighbour leaves the initial pair at $t_1$ and returns to the final pair at $t_2$. There are $z$ choices for this neighbour. In the right panel of Fig.~\ref{fig:switch_decomposition}, it is $j_1$. Between these two flips, the pair $\{j_2,j_3\}$ keeps the site blocked. The initial partner $j_2$ stays down from $0$ to $t_2$ and flips before $t$, giving $\hat\phi(t_2)-\hat\phi(t)$. The final partner $j_3$ stays down from $t_1$ to $t$ but has failed to stay down throughout $[0,t_1]$, giving $\hat\phi(t-t_1)-\hat\phi(t)$. These two factors multiply because $j_2$ and $j_3$ belong to distinct branches. Denote by $W_{\rm s}(t_1,t_2)\,dt_1dt_2$ the probability of a two-switch history in which a specified neighbour ends the initial interval with its first up-flip in $[t_1,t_1+dt_1]$ and starts the final interval with its last down-flip in $[t_2,t_2+dt_2]$.

A second possibility is that one neighbour leaves the initial pair at $t_1$ and a different neighbour enters the final pair at $t_2$. There are $z(z-1)$ choices for this ordered pair. Denote the corresponding probability for a specified ordered pair by $W_{\rm d}(t_1,t_2)\,dt_1dt_2$. Summing over the choices of neighbours and multiplying by the probability $p$ that the central site is initially down gives
\begin{equation}
\label{eq:I2node}
\begin{aligned}
\phi_b^{(2)}(t)
={}&p z\int_0^t dt_1\int_{t_1}^t dt_2\,
\bigl[W_{\rm s}(t_1,t_2)\\
&\hspace{69pt}{}+(z-1)W_{\rm d}(t_1,t_2)\bigr].
\end{aligned}
\end{equation}

To evaluate these probabilities, we say that a neighbour covers an interval if it stays down throughout that interval. The probability that it covers two adjacent intervals of total length $s$ is $\hat\phi(s)$. For the two outer intervals, let $D(t_1,t_2;t)$ be the probability that a neighbour covers both $[0,t_1]$ and $[t_2,t]$. It can stay down throughout $[0,t]$, with probability $\hat\phi(t)$, or it can first flip up at some $s$ between $t_1$ and $t_2$ and make its last return between $s$ and $t_2$. Under the local re-equilibration assumption of Sec.~\ref{subsec:two_switch_cavity}, this gives
\begin{equation}
\begin{aligned}
D(t_1,t_2;t)\simeq{}&\hat\phi(t)+\int_{t_1}^{t_2}ds\,
[-\hat\phi'(s)]\\
&\quad{}\times[\hat\phi(t-t_2)-\hat\phi(t-s)].
\end{aligned}
\end{equation}

Let $P_n(i,j)$ be the probability that, among $n$ neighbours, exactly $i$ cover $[0,t_1]$, exactly $j$ cover $[t_2,t]$, and at least two cover $[t_1,t_2]$. To compute this probability, give each neighbour a factor $x$ if it covers the initial interval and a factor $y$ if it covers the final interval. A neighbour covering both therefore carries the factor $xy$.

For a single neighbour, define a polynomial $A(x,y)$ with one term for each possible weight. Its constant term is the probability that the neighbour covers neither outer interval. The coefficients of $x$, $y$ and $xy$ are the probabilities that it covers only the initial interval, only the final interval, or both, respectively. To keep track of the middle interval as well, define a second polynomial $B(x,y)$. For each weight, its coefficient is the joint probability that the neighbour has that weight and covers the middle interval. Setting $x=y=1$ therefore gives $A(1,1)=1$ and $B(1,1)=\hat\phi(t_2-t_1)$, the probability of staying down throughout the middle interval. Explicitly,
\begin{equation}
\begin{aligned}
A(x,y)={}&1+(x-1)\hat\phi(t_1)\\
 &+(y-1)\hat\phi(t-t_2)\\
 &+(x-1)(y-1)D(t_1,t_2;t),\\[2pt]
B(x,y)={}&\hat\phi(t_2-t_1)+(x-1)\hat\phi(t_2)\\
 &+(y-1)\hat\phi(t-t_1)\\
 &+(x-1)(y-1)\hat\phi(t).
\end{aligned}
\end{equation}
For example, the coefficient of $xy$ in $A$ is $D(t_1,t_2;t)$, since the neighbour must cover both outer intervals. In $B$ the same coefficient is $\hat\phi(t)$, since the neighbour must now stay down throughout all three intervals.

For $n$ independent branches we multiply one copy of $A$ for each neighbour. If exactly $i$ neighbours cover the initial interval and exactly $j$ cover the final interval, the product of all $n$ weights is $x^i y^j$. The coefficient of $x^i y^j$ in $A^n$ therefore sums the probabilities of all histories with these two counts.

We still require at least two neighbours to cover the middle interval. For each outer-interval event, $A$ includes all its histories and $B$ includes those in which the neighbour also covers the middle interval. Their difference $A-B$ therefore retains only histories in which that neighbour fails to cover the middle interval. Thus $(A-B)^n$ collects histories in which no neighbour covers the middle interval. If exactly one does, it contributes $B$ and each of the others contributes $A-B$. There are $n$ choices for that neighbour, giving $nB(A-B)^{n-1}$. Subtracting these two cases from $A^n$ and taking the coefficient with the required outer counts gives
\begin{equation}
\begin{aligned}
P_n(i,j)=[x^i y^j]\Bigl\{
 &A^n-(A-B)^n\\
 &{}-nB(A-B)^{n-1}\Bigr\},
\end{aligned}
\end{equation}
where $[x^i y^j]$ denotes the coefficient of $x^i y^j$.

For a specified neighbour that leaves at $t_1$ and returns at $t_2$, the other $z-1$ neighbours must supply one partner on each outer interval, giving $P_{z-1}(1,1)$. Writing $h(s)=-\hat\phi'(s)$, we approximate the joint density of the first exit and last return by $h(t_1)h(t-t_2)$ under the local re-equilibration assumption, as in Eq.~\eqref{eq:factExpr12}. This gives
\begin{equation}
 W_{\rm s}(t_1,t_2)\simeq h(t_1)h(t-t_2)\,P_{z-1}(1,1).
\end{equation}

For $W_{\rm d}$, choose two distinct neighbours $j$ and $k$. Neighbour $j$ stays down from $0$ until it flips up at $t_1$, so it belongs to the initial blocking pair. Neighbour $k$ flips down at $t_2$ and stays down until $t$, so it belongs to the final blocking pair. Neither stays down throughout $[t_1,t_2]$, so the pair that covers this interval must come from the other $z-2$ neighbours.

On the initial interval, $k$ can be the partner of $j$ if $k$ stayed down throughout $[0,t_1]$. Let $\ell$ be the probability of this event given the last down-flip of $k$ at $t_2$. On the final interval, $j$ can be the partner of $k$ if $j$ stays down throughout $[t_2,t]$. Let $r$ be the probability of this event given the first up-flip of $j$ at $t_1$.

For $k$ to cover the initial interval and flip down at $t_2$, its first up-flip must occur between $t_1$ and $t_2$. Under the local re-equilibration assumption, conditioning on its last down-flip at $t_2$ leaves the first-up-flip density $h(s)$ unchanged over this interval. Integrating $h(s)=-\hat\phi'(s)$ from $t_1$ to $t_2$ gives $\ell$. Reading the history of $j$ backwards gives $r$.
\begin{equation}
 \ell\simeq\hat\phi(t_1)-\hat\phi(t_2),\qquad
 r\simeq\hat\phi(t-t_2)-\hat\phi(t-t_1).
\end{equation}

Once $j$ and $k$ have been specified, $z-2$ neighbours remain. We therefore use $P_{z-2}$ in all four cases. At least two of these neighbours must cover the middle interval in every case. If neither $j$ nor $k$ covers the opposite outer interval, the remaining neighbours must supply both partners, giving $P_{z-2}(1,1)$. If only $k$ supplies the initial partner, the remaining neighbours must supply the final partner, giving $P_{z-2}(0,1)$. If only $j$ supplies the final partner, they must supply the initial partner, giving $P_{z-2}(1,0)$. If both partners are already supplied, none of the remaining  neighbours may cover either outer interval, giving $P_{z-2}(0,0)$. Since the two specified flips occur on independent branches, their joint density is $h(t_1)h(t-t_2)$. Adding the four possibilities gives
\begin{equation}
\begin{aligned}
W_{\rm d}(t_1,t_2)
={}&h(t_1)h(t-t_2)\bigl[
 (1-\ell)(1-r)P_{z-2}(1,1)\\
 &+\ell(1-r)P_{z-2}(0,1)\\
 &+(1-\ell)rP_{z-2}(1,0)+\ell rP_{z-2}(0,0)\bigr].
\end{aligned}
\end{equation}
\onecolumngrid
For $z=3$, only one neighbour remains to cover the middle interval, whereas two are required. Thus $W_{\rm d}=0$.

\section{Coefficients of the logarithmic expansion}
\label{app:coefficients}

In this appendix we report the coefficients entering the analysis of Secs.~\ref{sec:tricritical} and~\ref{sec:aeff}. All quantities refer to the tricritical point of the mixed model, $z=4$, $c=1/2$, $p=p_c=2/3$, within the averaged factorization approximation.

\subsection{Coefficients $G_{n,m}$ and $H_{n,m,k}$}

The integrals~\eqref{eq:defGnm} and~\eqref{eq:defHnmk} reduce to combinations of Riemann zeta values of weight $n+m$ and $n+m+k$, respectively. The coefficients are symmetric, $G_{n,m}=G_{m,n}$ and $H_{n,m,k}=H_{m,n,k}$; the second symmetry follows from the change of variables $x_1\to1-x_2$, $x_2\to1-x_1$ in Eq.~\eqref{eq:defHnmk}. In particular $G_{1,m}=(-1)^m\zeta(m+1)$. Table~\ref{tab:GH} lists the coefficients needed to write Eq.~\eqref{eq:A3gform} through order $y^{-11}$, i.e.\ $n+m\leq7$ and $n+m+k\leq5$. The closed forms have been identified with an integer-relation algorithm on numerical values computed with 30--40 significant digits.

\begin{table}[!ht]
\caption{Coefficients $G_{n,m}$, Eq.~\eqref{eq:defGnm}, for $n\leq m$ and $n+m\leq7$ (left), and $H_{n,m,k}$, Eq.~\eqref{eq:defHnmk}, for $n\leq m$ and $n+m+k\leq5$ (right). The remaining coefficients follow from $G_{m,n}=G_{n,m}$ and $H_{m,n,k}=H_{n,m,k}$.}
\label{tab:GH}
\begin{ruledtabular}
\begin{tabular}{cll|cll}
$(n,m)$ & $G_{n,m}$ & numerical value & $(n,m,k)$ & $H_{n,m,k}$ & numerical value\\
\hline
$(1,1)$ & $-\zeta(2)$ & $-1.6449341$ & $(1,1,1)$ & $-2\zeta(3)$ & $-2.4041138$\\
$(1,2)$ & $\zeta(3)$ & $1.2020569$ & $(1,1,2)$ & $\frac{11}{2}\zeta(4)$ & $5.9527778$\\
$(1,3)$ & $-\zeta(4)$ & $-1.0823232$ & $(1,2,1)$ & $3\zeta(4)$ & $3.2469697$\\
$(1,4)$ & $\zeta(5)$ & $1.0369278$ & $(1,1,3)$ & $-4\zeta(5)-2\zeta(2)\zeta(3)$ & $-8.1023197$\\
$(1,5)$ & $-\zeta(6)$ & $-1.0173431$ & $(1,2,2)$ & $-6\zeta(5)-\zeta(2)\zeta(3)$ & $-8.1988709$\\
$(1,6)$ & $\zeta(7)$ & $1.0083493$ & $(1,3,1)$ & $-4\zeta(5)$ & $-4.1477110$\\
$(2,2)$ & $-\frac{1}{4}\zeta(4)$ & $-0.27058081$ & $(2,2,1)$ & $-6\zeta(5)+2\zeta(2)\zeta(3)$ & $-2.2669578$\\
$(2,3)$ & $2\zeta(5)-\zeta(2)\zeta(3)$ & $0.096551160$ & & & \\
$(2,4)$ & $\frac{1}{2}\zeta^2(3)-\frac{3}{4}\zeta(6)$ & $-0.040536897$ & & & \\
$(2,5)$ & $3\zeta(7)-\zeta(2)\zeta(5)-\zeta(3)\zeta(4)$ & $0.018355928$ & & & \\
$(3,3)$ & $\zeta^2(3)-\frac{23}{16}\zeta(6)$ & $-0.017489853$ & & & \\
$(3,4)$ & $5\zeta(7)-2\zeta(2)\zeta(5)-\frac{5}{4}\zeta(3)\zeta(4)$ & $0.0041231652$ & & & \\
\end{tabular}
\end{ruledtabular}
\end{table}

\subsection{Coefficients of $h(g)$ and of the effective exponent}

The coefficients of the expansion~\eqref{eq:hexp} are
\begin{align}
h_1&=-\frac{1}{\pi}\simeq-0.31830989,\qquad h_2=\frac{9\,\zeta(3)}{\pi^4}\simeq0.11106265,\qquad h_3=\frac{7\pi^6-7344\,\zeta^2(3)}{32\,\pi^7}\simeq-0.040164983,\nonumber\\
h_4&=\frac{3\left[218160\,\zeta^3(3)+2640\,\pi^4\zeta(5)-357\,\pi^6\zeta(3)\right]}{80\,\pi^{10}}\simeq0.093306905,\nonumber\\
h_5&=\frac{1}{10240\,\pi^{13}}\Big[8213\,\pi^{12}+9596448\,\pi^6\zeta^2(3)-86261760\,\pi^4\zeta(3)\zeta(5)
-3604642560\,\zeta^4(3)\Big]\simeq0.098288560,\nonumber\\
h_6&=\frac{3}{4480\,\pi^{16}}\Big[25692992640\,\zeta^5(3)+922531680\,\pi^4\zeta^2(3)\zeta(5)-95800320\,\pi^6\zeta^3(3)\nonumber\\
&\qquad+2620800\,\pi^8\zeta(7)-241080\,\pi^{10}\zeta(5)-44881\,\pi^{12}\zeta(3)\Big]\simeq-0.067284480.
\label{eq:hcoeffs}
\end{align}
\noindent The coefficients $h_1$, $h_2$, $h_3$ are determined by the one-switch theory alone, while $h_4$, $h_5$, $h_6$ depend also on the two-switch contribution. The coefficients of the effective exponent~\eqref{eq:aeffexp} are
\begin{align}
a_1&=\frac{2^{3/4}}{\pi}\simeq0.53533128,\qquad a_2=-\frac{9\sqrt2\,\zeta(3)}{\pi^4}\simeq-0.15706631,\nonumber\displaybreak[1]\\
a_3&=\frac{2^{1/4}\left[22032\,\zeta^2(3)-37\pi^6\right]}{96\,\pi^7}\simeq-0.015324913,\qquad a_4=-h_4\simeq-0.093306905,\nonumber\displaybreak[1]\\
a_5&=\frac{2^{3/4}}{184320\,\pi^{13}}\Big[32441783040\,\zeta^4(3)+776355840\,\pi^4\zeta(3)\zeta(5)-82842912\,\pi^6\zeta^2(3)
-55517\,\pi^{12}\Big]\simeq-0.013822567,\nonumber\displaybreak[1]\\
a_6&=-\frac{\sqrt2}{8960\,\pi^{16}}\Big[77078977920\,\zeta^5(3)+2767595040\,\pi^4\zeta^2(3)\zeta(5)-275184000\,\pi^6\zeta^3(3)\nonumber\\
&\qquad+7862400\,\pi^8\zeta(7)-575400\,\pi^{10}\zeta(5)-147915\,\pi^{12}\zeta(3)\Big]\simeq0.012495805.
\label{eq:acoeffs}
\end{align}

\subsection{Coefficients of $g(y)$ and $\phi(y)$}

Table~\ref{tab:gphi} lists the coefficients $\tilde c_{n,k}$ of the cavity persistence, Eq.~\eqref{eq:ansatzG}, obtained by solving Eq.~\eqref{eq:A3gform} order by order, together with the corresponding coefficients $c_{n,k}$ of the site persistence, Eq.~\eqref{eq:sitelogseries}. The lowest ones are $\tilde c_{2,0}=4\pi^2$, $\tilde c_{3,1}=144\,\zeta(3)$, $c_{4,0}=32\pi^4$ and $c_{5,1}=2304\,\pi^2\zeta(3)$. The coefficients $\tilde c_{n,k}$ with $n\leq4$ are fixed by the one-switch theory, while those with $n=5,6,7$ also depend on the two-switch contribution; correspondingly, the coefficients $c_{n,k}$ with $n\leq6$ form the one-switch prediction of Fig.~\ref{fig:A3dyn}, and those with $n\leq9$ the prediction including the two-switch term.

\begin{table}[!ht]
\caption{Coefficients of the logarithmic expansions of the cavity persistence, $\tilde c_{n,k}$ in Eq.~\eqref{eq:ansatzG}, and of the site persistence, $c_{n,k}$ in Eq.~\eqref{eq:sitelogseries} (bottom). In the bottom block the rows $n=8$ and $n=9$ are given in units of $10^6$ and $10^7$, respectively.}
\label{tab:gphi}
\begin{ruledtabular}
\begin{tabular}{lcrrrrrr}
Observable & $n$ & $k=0$ & $k=1$ & $k=2$ & $k=3$ & $k=4$ & $k=5$\\
\hline
Cavity persistence, $\tilde c_{n,k}$ & 2 & $39.4784$ & & & & & \\
& 3 & $0$ & $173.096$ & & & & \\
& 4 & $13.8440$ & $-379.477$ & $569.215$ & & & \\
& 5 & $-2454.57$ & $953.323$ & $-2911.73$ & $1663.85$ & & \\
& 6 & $-15040.3$ & $-28995.6$ & $11608.3$ & $-14286.6$ & $4559.54$ & \\
& 7 & $23142.7$ & $-134269$ & $-216149$ & $82217.5$ & $-56976.2$ & $11995.0$\\
\hline
Site persistence, $c_{n,k}$ & 4 & $3117.09$ & & & & & \\
& 5 & $0$ & $27334.3$ & & & & \\
& 6 & $-79852.4$ & $-59924.6$ & $149811$ & & & \\
& 7 & $-387611$ & $-918985$ & $-722546$ & $656860$ & & \\
& 8 ($\times10^{6}$) & $0.777768$ & $-3.93360$ & $-5.46735$ & $-5.13610$ & $2.52005$ & \\
& 9 ($\times10^{7}$) & $1.88209$ & $2.22643$ & $-2.25084$ & $-2.07029$ & $-2.80443$ & $0.883947$\\
\end{tabular}
\end{ruledtabular}
\end{table}

\twocolumngrid

\bibliographystyle{apsrev4-2}
\bibliography{biblio}

@article{dawson2000higher,
  title={Higher-order glass-transition singularities in colloidal systems with attractive interactions},
  author={Dawson, K and Foffi, Giuseppe and Fuchs, Matthias and G{\"o}tze, Wolfgang and Sciortino, Francesco and Sperl, Matthias and Tartaglia, Piero and Voigtmann, Th and Zaccarelli, Emanuela},
  journal={Physical Review E},
  volume={63},
  number={1},
  pages={011401},
  year={2000},
  publisher={APS}
}

@article{gotze1987glass,
  title={The glass transition singularity},
  author={G{\"o}tze, W and Sj{\"o}gren, L},
  journal={Zeitschrift f{\"u}r Physik B Condensed Matter},
  volume={65},
  number={4},
  pages={415--427},
  year={1987},
  publisher={Springer}
}

@article{gotze2000universal,
  title={Universal and nonuniversal features of glassy relaxation in propylene carbonate},
  author={G{\"o}tze, W and Voigtmann, Th},
  journal={Physical Review E},
  volume={61},
  number={4},
  pages={4133},
  year={2000},
  publisher={APS}
}

@article{toninelli2005cooperative,
  title={Cooperative behavior of kinetically constrained lattice gas models of glassy dynamics},
  author={Toninelli, Cristina and Biroli, Giulio and Fisher, Daniel S},
  journal={Journal of statistical physics},
  volume={120},
  number={1},
  pages={167--238},
  year={2005},
  publisher={Springer}
}

@article{KAdyn,
  title = {Solution of the critical dynamics of the mean-field Kob-Andersen model},
  author = {Perrupato, Gianmarco and Rizzo, Tommaso},
  journal = {Phys. Rev. E},
  volume = {112},
  issue = {4},
  pages = {045402},
  numpages = {11},
  year = {2025},
  month = {Oct},
  publisher = {American Physical Society},
  doi = {10.1103/yms3-km6k},
  url = {https://link.aps.org/doi/10.1103/yms3-km6k}
}

@Article{FAdyn,
	title={{Theory of kinetically-constrained-models dynamics}},
	author={Gianmarco Perrupato and Tommaso Rizzo},
	journal={SciPost Phys.},
	volume={18},
	pages={020},
	year={2025},
	publisher={SciPost},
	doi={10.21468/SciPostPhys.18.1.020},
	url={https://scipost.org/10.21468/SciPostPhys.18.1.020},
}

@article{perrupato2023thermodynamics,
  title = {Thermodynamics of the Fredrickson-Andersen model on the Bethe lattice},
  author = {Perrupato, Gianmarco and Rizzo, Tommaso},
  journal = {Phys. Rev. E},
  volume = {110},
  issue = {4},
  pages = {044312},
  numpages = {22},
  year = {2024},
  month = {Oct},
  publisher = {American Physical Society},
  doi = {10.1103/PhysRevE.110.044312},
  url = {https://link.aps.org/doi/10.1103/PhysRevE.110.044312}
}

@article{ritort2003glassy,
  title={Glassy dynamics of kinetically constrained models},
  author={Ritort, Felix and Sollich, Peter},
  journal={Advances in physics},
  volume={52},
  number={4},
  pages={219--342},
  year={2003},
  publisher={Taylor \& Francis}
}

@incollection{garrahan2011kinetically,
  title={Kinetically constrained models},
  author={Garrahan, Juan P and Sollich, Peter and Toninelli, Cristina},
  booktitle={Dynamical Heterogeneities in Glasses, Colloids, and Granular Media},
  editor={Berthier, Ludovic and Biroli, Giulio and Bouchaud, Jean-Philippe and Cipelletti, Luca and van Saarloos, Wim},
  series={International Series of Monographs on Physics},
  volume={150},
  chapter={10},
  pages={341--369},
  year={2011},
  publisher={Oxford University Press},
  address={Oxford},
  doi={10.1093/acprof:oso/9780199691470.003.0010}
}

@article{gotze2004critical,
  author={G{\"o}tze, W. and Sperl, M.},
  title={Critical decay at higher-order glass-transition singularities},
  journal={J. Phys.: Condens. Matter},
  volume={16},
  number={42},
  pages={S4807--S4830},
  year={2004},
  doi={10.1088/0953-8984/16/42/001}
}

@article{gotze1989logarithmic,
  title={Logarithmic decay laws in glassy systems},
  author={G{\"o}tze, W and Sj{\"o}gren, L},
  journal={Journal of Physics: Condensed Matter},
  volume={1},
  number={26},
  pages={4203},
  year={1989},
  publisher={IOP Publishing}
}

@article{sellitto2010dynamic,
  title={Dynamic facilitation picture of a higher-order glass singularity},
  author={Sellitto, Mauro and De Martino, Daniele and Caccioli, Fabio and Arenzon, Jeferson J},
  journal={Physical review letters},
  volume={105},
  number={26},
  pages={265704},
  year={2010},
  publisher={APS}
}

@article{chalupa1979bootstrap,
  title={Bootstrap percolation on a Bethe lattice},
  author={Chalupa, John and Leath, Paul L and Reich, Gary R},
  journal={Journal of Physics C: Solid State Physics},
  volume={12},
  number={1},
  pages={L31},
  year={1979},
  publisher={IOP Publishing}
}

@article{schwarz2006onset,
  title={The onset of jamming as the sudden emergence of an infinite k-core cluster},
  author={Schwarz, JM and Liu, Andrea J and Chayes, LQ},
  journal={EPL (Europhysics Letters)},
  volume={73},
  number={4},
  pages={560},
  year={2006},
  publisher={IOP Publishing}
}

@article{sellitto2005facilitated,
  title={Facilitated spin models on Bethe lattice: Bootstrap percolation, mode-coupling transition and glassy dynamics},
  author={Sellitto, Mauro and Biroli, Giulio and Toninelli, Cristina},
  journal={EPL (Europhysics Letters)},
  volume={69},
  number={4},
  pages={496},
  year={2005},
  publisher={IOP Publishing}
}

@article{ikeda2015fredrickson,
  title={Fredrickson-Andersen model on Bethe lattice with random pinning},
  author={Ikeda, Harukuni and Miyazaki, Kunimasa},
  journal={EPL (Europhysics Letters)},
  volume={112},
  number={1},
  pages={16001},
  year={2015},
  publisher={IOP Publishing}
}

@book{gotze2008complex,
  title={Complex dynamics of glass-forming liquids: A mode-coupling theory},
  author={G{\"o}tze, Wolfgang},
  volume={143},
  year={2008},
  publisher={OUP Oxford}
}

@article{fredrickson1984kinetic,
  title={Kinetic ising model of the glass transition},
  author={Fredrickson, Glenn H and Andersen, Hans C},
  journal={Phys. Rev.    Lett.},
  volume={53},
  number={13},
  pages={1244},
  year={1984},
  publisher={APS}
}

@article{fredrickson1985facilitated,
  title={Facilitated kinetic Ising models and the glass transition},
  author={Fredrickson, Glenn H and Andersen, Hans C},
  journal={J. Chem. Phys. },
  volume={83},
  number={11},
  pages={5822--5831},
  year={1985},
  publisher={AIP}
}

\end{document}